\documentclass[%
 reprint,
 amsmath,amssymb,
 aps,
]{revtex4-2}
\usepackage{algorithm}
\usepackage{algpseudocode}

\usepackage{braket}
\usepackage{graphicx}
\usepackage{dcolumn}
\usepackage{bm}
\usepackage{amsmath}

\usepackage{float}
\usepackage{circuitikz}
\usepackage{mathtools} 
\usepackage{amsthm} 
\usepackage{verbatim} 
\newtheorem{definition}{Definition}
\newtheorem{theorem}{Theorem}
\newtheorem{lemma}{Lemma}
\newtheorem{corollary}{Corollary}
\newtheorem{Proposition}{Proposition}
\usepackage{tikz}
\usepackage{xcolor} 

\begin{document}

\preprint{APS/123-QED}

\title{An Efficient Classical Algorithm for Computing Magic in Weighted Hypergraph States, with Applications to T-Count Estimation}

\author{Fansen Candra Funata$^{1,2}$}
\thanks{These authors contributed equally.}
\author{William E. Salazar$^{2}$}
\thanks{These authors contributed equally.}

\affiliation{$^1$Department of Electrical Engineering and Computer Science, Massachusetts Institute of Technology, Cambridge, MA 02139, United States}
\affiliation{$^2$Centre for Quantum Technologies, National University of Singapore, 3 Science Drive 2, Singapore 117543}
\author{Kwek Leong Chuan}%
 \email{kwekleongchuan@nus.edu.sg}
\affiliation{Centre for Quantum Technologies, National University of Singapore, 3 Science Drive 2, Singapore 117543}
\affiliation{MajuLab, CNRS-UNS-NUS-NTU International Joint Research Unit, Singapore UMI 3654, Singapore}
\affiliation{National Institute of Education, Nanyang Technological University, Singapore 637616, Singapore}
\affiliation{Quantum Science and Engineering Centre (QSec) and Electrical and Electronics Engineering, Nanyang Technological University, 50 Nanyang Ave, Singapore 639798}%




\date{\today}

\begin{abstract}
Quantum hypergraph states can serve as a key resource for measurement-based quantum computing (MBQC). Here, we investigate quantum magic in weighted hypergraph states through the lens of Stabilizer Rényi Entropy (SRE). We demonstrate that the SRE for a complete $k$-uniform weighted hypergraph is efficiently computable in $\mathcal{O}(n^7)$ time, enabling a detailed analysis of magic scaling across hypergraph with varying uniformity degree. Furthermore, using the Choi--Jamio{\l}kowski isomorphism, we show that the normalized Choi state of a weighted hypergraph unitary is Clifford-equivalent to the associated hypergraph state. This correspondence yields SRE-based lower bounds on the $T$-count of weighted hypergraph unitaries that admit exact Clifford+$T$ synthesis. Finally, we evaluate the magic of the quantum Fourier transform (QFT) through its Choi state and derive upper bounds on the stabilizer fidelity of states generated by a single weighted hyperedge.
\end{abstract}

\maketitle


\section{Introduction}

Quantum computing promises efficient solutions to problems that are otherwise deemed classically hard. Among the different proposals for realizing quantum computation, measurement-based quantum computation (MBQC) provides an alternative and experimentally verifiable paradigm \cite{Raussendorf/One_way_quantum_computer/2001,Raussendorf/Measurement_based_QC/2003,Walther/Experimental_one_way_QC/2005}.
Unlike the circuit model, MBQC replaces a fixed gate sequence with adaptive local measurements performed on a highly entangled resource state, typically a graph or cluster state \cite{Hein/Graph_state_entanglement/2004,Briegel/Persistent_entanglement/2001}. Hypergraph states extend this paradigm by generalizing pairwise controlled-phase interactions to multiqubit ones \cite{Rossi/Quantum_hypergraph_states/2013,Qu/Hypergraph_state_encoding/2013}.
Certain hypergraph states support universal and verifiable MBQC \cite{Takeuchi/Hypergraph_MBQC_universality/2019,Miller/MBQC_entanglement_hierarchy/2016,Morimae/Hypergraph_state_verification/2017} and have found applications in quantum algorithms \cite{Rossi/Hypergraph_Grover_search/2014,Qu/Hypergraph_state_encoding/2013} and, more recently, in quantum metrology \cite{Alexander/Metrology_SRE/2026,Rishabh/Magic_Fisher_info/2026}.

Entanglement is a natural resource to consider in explaining the computational power of these states. However, entanglement alone cannot fully account for quantum computational advantage. According to the Gottesman–Knill theorem, Clifford-generated stabilizer states remain classically tractable unless combined with non-Clifford resources \cite{Aaronson/Gottesman_knill/2004,Gottesman/Stabilizer_codes/1997}, making quantum magic (a non-Clifford resource) an indispensable prerequisite for universality. Graph states clearly demonstrate this distinction: despite possessing extensive entanglement, they belong to the stabilizer formalism and rely entirely on non-Clifford measurement schemes to achieve MBQC universality \cite{Li/MBQC_magic/2025,Raussendorf/Measurement_based_QC/2003}. Hypergraph states present a compelling alternative, as their non-local generating interactions naturally embed quantum magic directly into the resource state \cite{Chen/Hypergraph_state_magic/2024,Guhne/Hypergraph_state_entanglement/2014}.


For fault-tolerant architectures, non-Clifford gates are typically realized by utilizing distilled magic states \cite{Bravyi/Magic_state_computation/2005,Bravyi/Low_overhead_distillation/2012}. Given that the production of magic states is costly, their consumption provides a practical measure of the cost of non-Clifford computation. In the Clifford+\(T\) gate set \cite{Giles/Exact_Clifford_T_synthesis/2013,Kliuchnikov/Exact_single_qubit_synthesis/2013}, this cost is often measured by the \(T\)-count, while stabilizer R\'enyi entropies (SREs) quantify the underlying magic \cite{Leone/Stabilizer_Renyi_entropy/2022,Haug/Stabilizer_entropy_monotones/2023}. Recent work combines them with stabilizer-nullity bounds to relate unitary magic, Choi-state magic, and \(T\)-count \cite{Jiang/T_count_nullity/2023,Hou/Magic_injection/2026,Beverland/Non_Clifford_lower_bounds/2020}. In this letter, we make this route concrete for weighted hypergraph unitaries by showing that their Choi states are Clifford-equivalent to the associated weighted hypergraph states. For complete common-phase \(k\)-uniform families, permutation symmetry reduces the SRE calculation at any fixed R\'enyi index to Dicke and Pauli classes, giving an \(\mathcal{O}(n^7)\) algorithm. The reduction also applies to permutation-invariant pure states supplied in the Dicke basis. We finally examine the single-hyperedge limit and, separately, use the Choi representation to study the quantum Fourier transform.

\begin{figure*}[htbp]
    \centering
    \includegraphics[width = 0.82\linewidth]{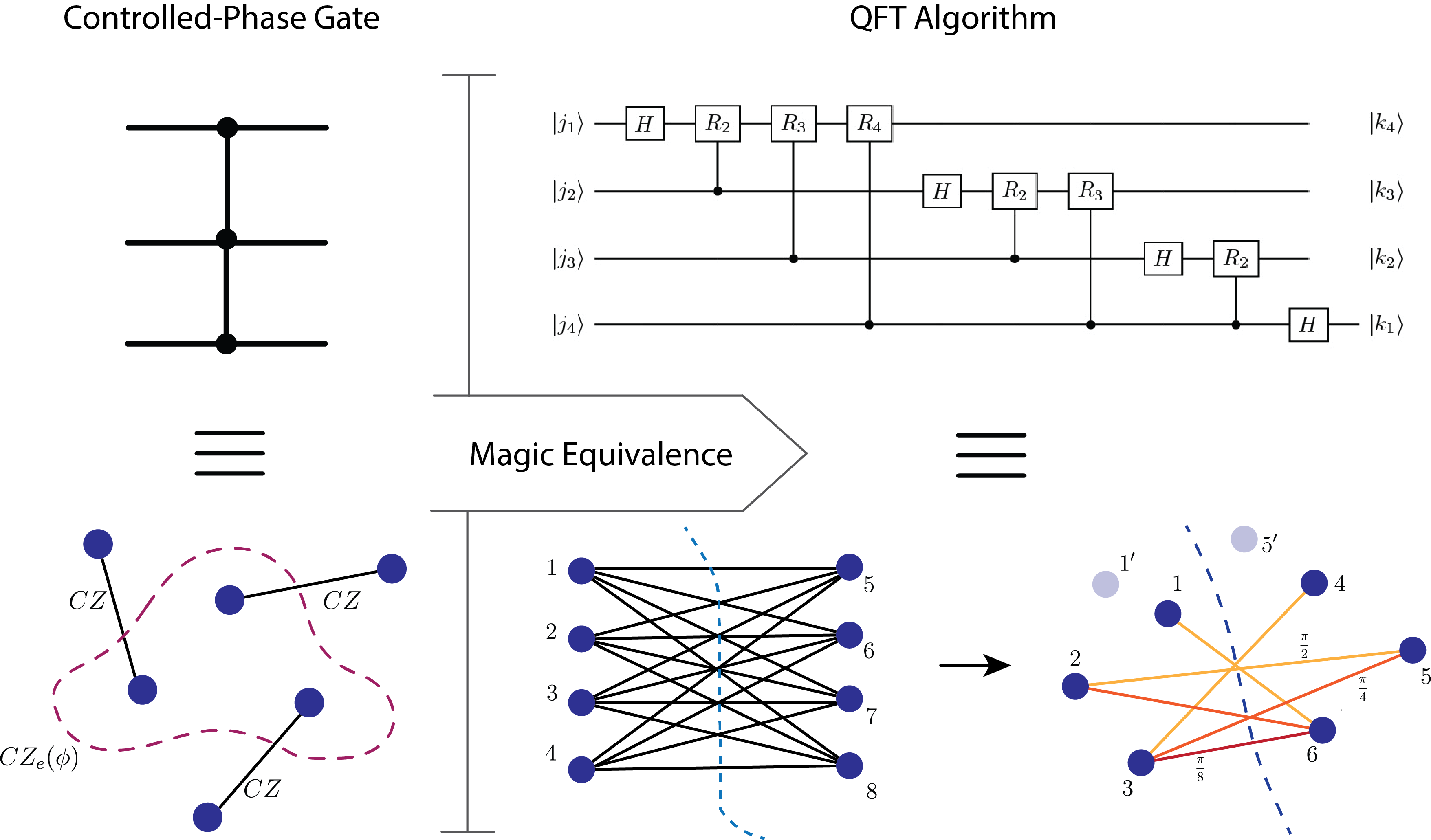}\\[5pt]
    
    \caption{Choi-state representations of a three-qubit controlled-phase gate \(CZ_e(\phi)\), with \(|e|=3\), and the \(n=4\) quantum Fourier transform (QFT). Left: applying Hadamard gates to the Choi state's ancilla qubits and then controlled-\(Z\) gates between matched ancilla and system qubits yields \(\ket{+}^{\otimes n}\otimes\ket{H(\phi)}\), establishing the magic equivalence with the weighted hypergraph state. Right: the QFT Choi state is represented by a complete bipartite weighted graph state. Edges with phases that are integer multiples of \(2\pi\) act as the identity; the edges with phase \(\pi\) are Clifford \(CZ\) gates and can be removed by applying the same gates. Two qubits are then isolated in \(\ket{+}\) states, leaving \(2n-2\) connected qubits that determine the magic.}
    \label{fig: intro figure - main findings}
\end{figure*}

\section{Preliminaries}

In this section, we review the basic properties of graph and hypergraph states and the measures of nonstabilizerness used below. For further reading, see Ref.~\cite{Poderini/Hypergraph_states_review/2026}. To set notation, let $\mathcal{P}_{n}=\{\mathbb{I},X,Y,Z\}^{\otimes n}$ be the set of $n$-qubit Pauli strings. Including phases gives the $n$-qubit Pauli group $\widetilde{\mathcal P}_n=\{\omega P:\omega\in\{\pm1,\pm i\},\ P\in\mathcal P_n\}$. The Clifford group is its normalizer, namely $\mathcal{C}_{n}=\{U \in U(2^{n}) \;| \;U\widetilde{\mathcal P}_{n}U^{\dagger}=\widetilde{\mathcal P}_{n}\}$, where global phases of $U$ are irrelevant.

\subsection{Graph \& Hypergraph States}

Let $G=(V,E)$ be an undirected graph with $n=|V|$ vertices,
$V=\{v_{1},\dots,v_n\}$, and edges $E\subseteq \{\{i,j\}:i,j\in V,\ i\neq j\}$. Its associated graph state is the $n$-qubit state
\begin{equation}
    \ket{G}=\prod_{\{i,j\}\in E} CZ_{ij}\ket{+}^{\otimes n}.
\end{equation}
Here $CZ_{ij}$ denotes the controlled-$Z$ gate
$CZ={\rm diag}(1,1,1,-1)$ acting over the $i$ and $j$ qubits, and
$\ket{+}=(\ket{0}+\ket{1})/\sqrt{2}$. Graph states are stabilizer states, namely, they are the unique simultaneous $+1$ eigenstates of the following $n$ commuting Pauli operators
\begin{equation}
    S_l=X_l\prod_{m\in N(l)}Z_m,
    \qquad S_l\ket{G}=\ket{G},
\end{equation}
where $N(l)$ denotes the neighborhood of vertex $l$.

Ref.~\cite{Rossi/Quantum_hypergraph_states/2013} generalized graph states by replacing the underlying graph with a hypergraph. A hypergraph $H=(V,E)$ consists of a set $V$ of $n=|V|$ vertices and a set $E$ of hyperedges, each of which can be an arbitrary subset of $V$. A hyperedge containing $k$ vertices is called a $k$-hyperedge. We call $H$ complete and $k$-uniform, denoted by $H_{n,k}$, if $E$ contains every $k$-element subset of $V$; thus, $|E|=\binom{n}{k}$. When $k=n$, there is a single $n$-vertex hyperedge, and we abbreviate $H_{n,n}$ as $H_n$.

\begin{definition}[Hypergraph states \cite{Rossi/Quantum_hypergraph_states/2013}]
\label{Def:hypergraph_state}
\label{def:k-uniform-hypergraph}

Given a hypergraph $H=(V,E)$ on $n=|V|$ vertices, we associate to it the $n$-qubit state
\begin{equation}
    \ket{H}=\prod_{e\in E}CZ_e\ket{+}^{\otimes n},
\end{equation}
where $CZ_e$ denotes the multiple controlled-$Z$ phase gate acting on all qubits in the hyperedge $e$, defined by $CZ_{e}=I-2 \Pi_{e}$ with $\Pi_{e}=\otimes_{l\in e} \ket{1}\bra{1}_{l}$ the projector over the $\ket{1}$ state in the hyperedge $e$. Namely, $CZ_e$ acts as the identity on all computational-basis states except the state in which every qubit in $e$ is in $\ket{1}$. For a complete $k$-uniform hypergraph on $n$ vertices, we denote the associated state by $\ket{H_{n,k}}$.
\end{definition}

From this definition, we recover graph states for the $|e|=2$ case \footnote{We also make use of the convention $CZ_{\emptyset}=-\mathbb{I}$ \cite{Rossi/Quantum_hypergraph_states/2013}}. Similar to graph states, hypergraph states are invariant under the commuting operators
\begin{equation}
    K_i=X_i\prod_{e\in E(i)}CZ_{e\backslash\{i\}},
    \qquad K_i\ket{H}=\ket{H},
\end{equation}
where $E(i)=\{e\in E:i\in e\}$. Unlike graph-state stabilizer generators, the operators $K_i$ need not be Pauli operators when $H$ contains hyperedges with $|e|>2$. Such a multi-qubit $CZ_e$ gate is non-Clifford and can introduce nonstabilizerness into the hypergraph state.

We now consider weighted hypergraph states.

\begin{definition}[Weighted hypergraph states]
\label{def:weighted-hypergraph}
Let $H=(V,E)$ be a hypergraph and let
$\boldsymbol\phi=(\phi_e)_{e\in E}$ be a phase map assigning a phase to each hyperedge. Define
\begin{equation}
    U_H(\boldsymbol\phi)=\prod_{e\in E}CZ_e(\phi_e),
    \qquad
    \ket{H(\boldsymbol\phi)}
    =U_H(\boldsymbol\phi)\ket{+}^{\otimes n},
    \label{eq:general-weighted-hypergraph}
\end{equation}
where $CZ_e(\phi_e)=\mathbb{I}-(1-e^{i\phi_e})\Pi_e$.
When all hyperedges carry the same phase, $\phi_e=\phi$, we use the
abbreviations $U_{H(\phi)}$ and $\ket{H(\phi)}$. For $\phi=\pi$, this
common-phase specialization reduces to the unweighted hypergraph state in
Definition~\ref{Def:hypergraph_state}.
\end{definition}
Weighted hypergraph states (WHS) extend hypergraph states by introducing a phase map. The common-phase family $\ket{H(\phi)}$ used in the Dicke-basis reduction is the special case in which this map is constant. Moreover, weighted hypergraph states form a subset of the broader family of locally maximally entangled states (LME) \cite{Kruszynska/Local_entanglability/2009}.

\subsection{\label{sec:level1} Measures of Nonstabilizerness}

Operations restricted to Clifford unitaries acting on stabilizer states are not enough for universal quantum computation. Achieving universality requires the inclusion of non-Clifford resources, commonly referred to as nonstabilizerness or magic. Several measures of magic have been introduced in the literature \cite{Tirrito/Stabilizer_flatness/2024,Leone/Stabilizer_Renyi_entropy/2022,Salazar/Stabilizer_work/2026}. In this work, we quantify quantum magic using the stabilizer Rényi entropy.

\begin{definition}[Stabilizer Rényi entropy \cite{Leone/Stabilizer_Renyi_entropy/2022}]
\label{def:Stab_renyi}

Given an $n$-qubit pure state $\ket{\psi}$, consider the list of $4^{n}$ Pauli expectations
\begin{equation}
    \Xi(\psi)=\left\{ \frac{1}{2^{n}}\braket{\psi|P|\psi}^{2}, \forall \; P\in \mathcal{P}_{n}\right\}.
\end{equation}
$\Xi(\psi)$ forms a probability distribution. For $\alpha\geq0$ with $\alpha\neq1$, the order-$\alpha$ stabilizer Rényi entropy is the order-$\alpha$ Rényi entropy of this distribution, namely
\begin{equation*}
 M_{\alpha}(\ket{\psi})=\frac{1}{1-\alpha}\log\left(\frac{1}{2^{n}}\sum_{P \in \mathcal{P}_{n}}|\braket{\psi|P|\psi}|^{2\alpha}\right).
\end{equation*}
At $\alpha=0$, only nonzero Pauli expectations contribute to the sum; $M_1$ is defined by the continuous limit as $\alpha\to1$.
    
\end{definition}

From a resource-theoretic perspective, Ref.~\cite{Leone/SRE_monotones/2024} showed that for $\alpha\geq2$ the stabilizer Rényi entropy is a stabilizer monotone. In particular, it is (i) faithful, in the sense that $M_{\alpha}(\ket{\psi})=0$ if and only if $\ket{\psi}$ is a stabilizer state; (ii) invariant under Clifford unitaries, i.e., $M_{\alpha}(C\ket{\psi})=M_{\alpha}(\ket{\psi})$ for all $C\in\mathcal{C}_{n}$; and (iii) additive, i.e., $M_{\alpha}(\ket{\psi}\otimes\ket{\varphi})=M_{\alpha}(\ket{\psi})+M_{\alpha}(\ket{\varphi})$.

%

We now sketch the main classical and quantum algorithms for evaluating the SRE:

\begin{itemize}
    \item \emph{Classical algorithms for the SRE -- } The naive classical algorithm for evaluating the order-$\alpha$ SRE of an $n$-qubit pure state $\ket{\psi}$ computes the expectations of all $4^n$ Pauli strings from a classical representation of the state. When the state is stored as a complex vector of length $2^n$, this algorithm has $\mathcal{O}(8^n)$ complexity. Recent work \cite{Xuyang/Classical_efficient_SRE_exact/2025,Sierant/Classical_efficient_qudits_SRE/2026,Xiao/Classical_efficient_SRE_sampling/2026} uses the fast Walsh--Hadamard transform (FWHT) \cite{Shanks/walsh_haddamard_transform/1969} to reduce the cost to $\mathcal{O}(n4^n)$ for exact evaluation and $\mathcal{O}(4^n)$ for sampling. For the $M_2(\ket{\psi})$ case, let $c_y=\braket{y|\psi}$ and, for each bitstring $x$, define $f_x(k)=\overline{c_{k\oplus x}}c_k$ and its transform $\widehat f_x(z)=\operatorname{FWHT}[f_x](z)$. The relevant Pauli moment is
\begin{align*}
    \sum_{P\in\mathcal{P}_n}|\bra{\psi}P\ket{\psi}|^4
    &=\sum_{x,z\in\{0,1\}^n}|\widehat f_x(z)|^4,\\
    \widehat f_x(z)
    &=\sum_{k\in\{0,1\}^n}(-1)^{z\cdot k}f_x(k).
\end{align*}
Here $k$ indexes the transform input and $z$ its output. Since the FWHT of a length-$d$ vector costs $\mathcal{O}(d\log d)$, evaluating all $2^n$ transforms costs $\mathcal{O}(n4^n)$.

\item \emph{Quantum algorithms for the SRE -- } Ref.~\cite{Tobi/Quantum_SRE/2024} showed that Bell sampling with $\mathcal{O}(\alpha)$ copies and $\mathcal{O}(n\alpha)$ classical runtime suffices to build an unbiased estimator for the SRE at arbitrary $\alpha$. Ref.~\cite{Stratton/Quantum_SRE_purity/2026} obtained a similar complexity by encoding the order-$\alpha$ SRE as the purity of a channel that queries $\mathcal{O}(\alpha)$ copies, allowing the SRE to be estimated by purity-finding algorithms.
\end{itemize}

In the next section, we show that restricting to a particular nontrivial class of hypergraph states reduces the classical exponential overhead of evaluating the SRE.

\section{Results}

We first present an efficient classical algorithm for the SRE of permutation-invariant states, including complete $k$-uniform hypergraph states. We then use Choi--hypergraph duality to relate the SRE of these states to lower bounds on the $T$-count of the associated unitaries.

\subsection{Fast SRE for permutation-invariant states}

We start by studying the SRE of permutation-invariant states, namely states satisfying $\ket{\psi}=U_{\sigma}\ket{\psi}$ for every permutation unitary $U_{\sigma}$ on the $n$ qubits. These states belong to the symmetric subspace $\mathcal{S}_{n}\subset(\mathbb{C}^{2})^{\otimes n}$ and can be conveniently expressed in the Dicke basis:
\begin{equation*}
    \ket{\psi}=\sum_{w=0}^{n} \beta_{n}^{w}\,\ket{D_n^w},
    \quad {\rm with} \quad \ket{D_n^w}=\frac{1}{\sqrt{\binom{n}{w}}}
    \sum_{\substack{x\in\{0,1\}^n\\|x|=w}}\ket{x},
\end{equation*}
where the sum runs over all bitstrings with Hamming weight $w$.

For permutation-invariant states, the Pauli expectations depend only on the operator counts \((N_X,N_Y,N_Z,N_I)\), rather than on the positions of the operators in a Pauli string. There are \(\binom{n+3}{3}=\mathcal{O}(n^3)\) such count classes, and all strings in a class have the same expectation value. Theorem~\ref{thm:dicke-basis-sre-formulation} in the Supplemental Material gives the explicit class expectation in Eq.~\eqref{eq:dicke-pauli-class-expectation}; the call \textsc{DickeExpectation} below evaluates that formula. Grouping the classes yields an \(\mathcal{O}(n^7)\) algorithm for \(M_\alpha\) at any fixed \(\alpha\geq0\), \(\alpha\neq1\), assuming exact zero testing when \(\alpha=0\).

\refstepcounter{algorithm}
\label{alg:fast_sre_symmetric_dicke}
\noindent\fbox{%
\begin{minipage}{\dimexpr\columnwidth-2\fboxsep-2\fboxrule\relax}
\textbf{Algorithm~\thealgorithm. Fast SRE for symmetric states}\par\smallskip
\begin{algorithmic}[1]
\Require Dicke coefficients $\boldsymbol{\beta}_n=(\beta_n^0,\ldots,\beta_n^n)$,
         qubit number $n$, and Rényi index $\alpha\geq0$, $\alpha\neq1$
\Ensure Stabilizer Rényi entropy $M_\alpha$

\State $S_\alpha\gets0$

\ForAll{$(N_X,N_Y,N_Z)$ such that
        $N_X+N_Y+N_Z\leq n$}
    \State $N_I\gets n-N_X-N_Y-N_Z$
    \State $\mathbf N\gets(N_X,N_Y,N_Z,N_I)$
    \State $E_{\mathbf N}\gets
           \Call{DickeExpectation}{\boldsymbol{\beta}_n,\mathbf N}$
    \State $\mu_{\mathbf N}\gets
           \dfrac{n!}{N_X!N_Y!N_Z!N_I!}$

    \If{$\alpha=0$}
        \State $S_0\gets S_0+
               \mu_{\mathbf N}\,
               \mathbf 1[E_{\mathbf N}\neq0]$
    \Else
        \State $S_\alpha\gets S_\alpha+
               \mu_{\mathbf N}|E_{\mathbf N}|^{2\alpha}$
    \EndIf
\EndFor

\State \Return
$\displaystyle
M_\alpha= \frac{1}{1-\alpha}
\log_2\!\left(2^{-n}S_\alpha\right)$
\end{algorithmic}
\end{minipage}}

For every fixed Rényi index in the stated range, the evaluation takes \(\mathcal{O}(n^7)\) arithmetic operations. In particular, the algorithm computes the SRE of complete $k$-uniform hypergraph states in polynomial time.

Let \(K\subseteq\{0,\ldots,n\}\) be a uniformity set. For each \(r\in K\), the hypergraph \(H_{n,K}\) contains every \(r\)-element subset of its \(n\) vertices, and all hyperedges carry the common phase \(\phi\). Then, the Dicke coefficients needed by Algorithm~\ref{alg:fast_sre_symmetric_dicke} are given by the following lemma:

\begin{lemma}[Complete uniform hypergraph state in the Dicke basis]\label{lem: complete uniform hypergraph state in the dicke basis}
The weighted hypergraph state associated with the uniformity set \(K\) can be written as
\begin{equation}
    \ket{H_{n,K}(\phi)}
    =\frac{1}{2^{n/2}}
    \sum_{w=0}^{n}\sqrt{\binom{n}{w}}\,
    e^{i\phi\left(\sum_{r\in K}\binom{w}{r}\right)}
    \ket{D_n^w}.
    \label{eq:hypergraph-dicke-basis-main}
\end{equation}
\end{lemma}

\begin{proof}
A computational-basis state of Hamming weight \(w\) contains exactly \(\binom{w}{r}\) occupied subsets of size \(r\). It therefore acquires the phase \(e^{i\phi\sum_{r\in K}\binom{w}{r}}\). Grouping all computational-basis states with the same Hamming weight produces Equation \eqref{eq:hypergraph-dicke-basis-main}. A detailed derivation is left to the supplemental material.
\end{proof}

\subsection{Choi representation for Hypergraph states}

We start by introducing the result that provides the technical support for the rest of our findings. Given a weighted hypergraph \(H=(V,E)\) with phase map \(\boldsymbol\phi=(\phi_e)_{e\in E}\), let
\begin{equation*}
    U_H(\boldsymbol\phi)=\prod_{e\in E}CZ_e(\phi_e),
    \qquad
    \ket{H(\boldsymbol\phi)}=U_H(\boldsymbol\phi)\ket{+}^{\otimes n}.
\end{equation*}
The following lemma establishes that the magic content of the unitary $U_H(\boldsymbol\phi)$, represented through its normalized Choi state, is completely captured by the magic of $\ket{H(\boldsymbol\phi)}$.

\begin{lemma}[Choi--hypergraph duality]\label{lem:choi-hypergraph-duality}
Let \(U_H(\boldsymbol\phi)\) be the weighted hypergraph unitary defined above and let
\begin{equation}
    |U_H(\boldsymbol\phi)\rangle\rangle
    =\left(\mathbb{I}^{\otimes n}\otimes U_H(\boldsymbol\phi)\right)
    \ket{\Phi^+}^{\otimes n}
\end{equation}
be its normalized Choi state. There exists a Clifford unitary \(C_H\), composed only of single-qubit Hadamard gates and two-qubit controlled-\(Z\) gates, such that
\begin{equation}
    C_H|U_H(\boldsymbol\phi)\rangle\rangle
    =\ket{+}^{\otimes n}\otimes\ket{H(\boldsymbol\phi)}.
    \label{eq:choi-hypergraph-duality}
\end{equation}
\end{lemma}

\begin{proof}
The proof is constructive. Applying a Hadamard transform to the \(n\) ancilla qubits maps the \(n\) Bell pairs to a graph containing one controlled-\(Z\) edge between each ancilla and its corresponding system qubit. These edges are Clifford operations and can be removed by applying the same controlled-\(Z\) gates once more. The ancilla register is then left in \(\ket{+}^{\otimes n}\), while the system register is left in \(\ket{H(\boldsymbol\phi)}\). The complete derivation is provided in Appendix \ref{app : CZ_e^n gate equivalence}.
\end{proof}

As an immediate consequence, any magic monotone $\mathcal{M}$ invariant under the addition of stabilizer ancillae will coincide for both states. In particular, for $\mathcal{M}$ the SRE:
\begin{equation}
    M_{\alpha}\left(|U_H(\boldsymbol\phi)\rangle\rangle\right)
    =M_{\alpha}\left(\ket{H(\boldsymbol\phi)}\right).
    \label{eq:State_op_magic}
\end{equation}

\subsection{SRE Lower Bounds on the \(T\)-Count}

We now use the previous duality to obtain a lower bound on the non-Clifford cost of \(U_{H(\phi)}\). Throughout this section, \(t(U)\) denotes the minimum number of \(T\) gates required to synthesize \(U\) exactly using Clifford and \(T\) gates. Accordingly, the following statement applies whenever the weighted unitary admits an exact Clifford+\(T\) realization.

\begin{lemma}[Lower bound on the \(T\)-count]\label{lem:sre-t-count-bound}
Let \(U_{H(\phi)}\) be an exactly synthesizable weighted hypergraph unitary. Then, for \(\alpha\geq0\),
\begin{equation}
    M_{\alpha}\left(\ket{H(\phi)}\right)
    \leq M_0\left(\ket{H(\phi)}\right)
    \leq t\left(U_{H(\phi)}\right),
    \label{eq:sre-t-count-bound}
\end{equation}
where the strongest SRE-based lower bound is obtained at \(\alpha=0\).
\end{lemma}

\begin{proof}
By Lemma~\ref{lem:choi-hypergraph-duality}, the Choi state of \(U_{H(\phi)}\) and the hypergraph state $\ket{H(\phi)}$ have the same SRE. The Rényi hierarchy gives $M_\alpha\leq M_0$. Combining this with the bounds relating unitary \(\nu\)-nullity and \(T\)-count established in Refs.~\cite{Jiang/T_count_nullity/2023,Dowling/Magic_operator_space/2025} completes the proof.
\end{proof}

This result reduces lower bounding \(t(U_{H(\phi)})\) to evaluating the SRE of \(\ket{H(\phi)}\). For a general hypergraph, direct evaluation requires the expectations of \(4^n\) Pauli strings. For complete $k$-uniform hypergraph states, the symmetry-based algorithm described in the first Results subsection reduces this cost to polynomial time.

\begin{corollary}[Efficient \(T\)-count lower bound]\label{cor:efficient-t-count-bound}
For an exactly synthesizable complete \(k\)-uniform weighted hypergraph unitary, the lower bound
\begin{equation}
    M_0\left(\ket{H_{n,k}(\phi)}\right)
    \leq t\left(U_{H_{n,k}(\phi)}\right)
\end{equation}
can be evaluated in \(\mathcal{O}(n^7)\) time.
\end{corollary}

This result is the main computational consequence of the Choi--hypergraph duality: a synthesis lower bound that is exponentially difficult to evaluate for a general hypergraph becomes accessible in polynomial time for the complete \(k\)-uniform family.

\begin{figure}[htbp]
    \centering
    \includegraphics[width = 0.95\linewidth]{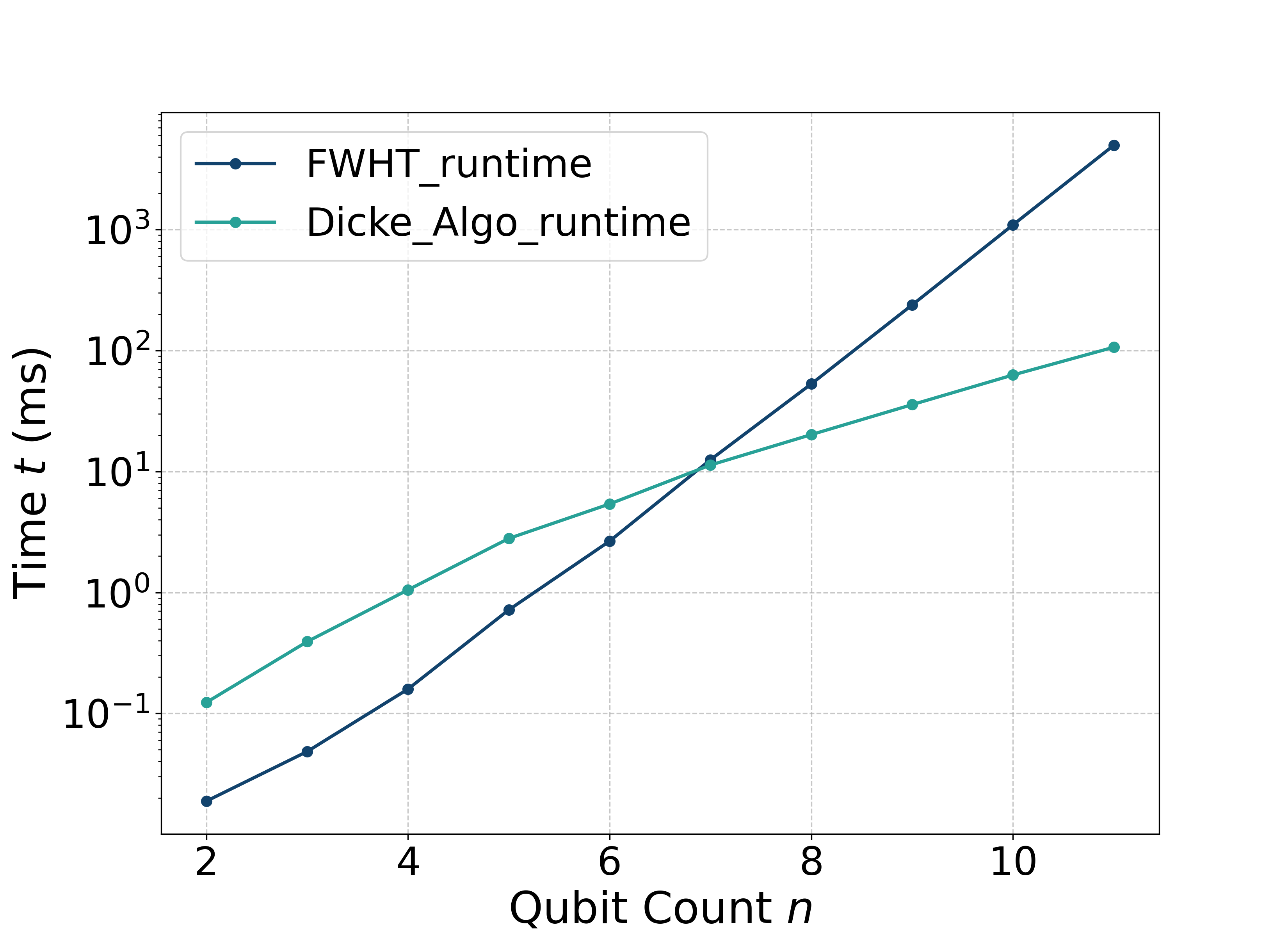}\\[5pt]
    \caption{Plot of the average process runtime \(t\) for evaluating the magic of complete \(k\) uniform hypergraphs as a function of the number of qubits \(n\) in the hypergraph state for the FWHT and Dicke Basis Algorithm. The value of \(k\) is chosen such that the number of edges is maximized, i.e. \(k = \lfloor \frac{n}{2}\rfloor\). The runtime \(t\) in the plot shows the average runtime of each algorithm over 150 repeats. As expected, the FWHT algorithm behaves like \(\mathcal{O}(n \cdot 4^n\)), while the Dicke basis algorithm increases at a slower rate for large \(n\) due to its \(\mathcal{O}(n^7)\) time complexity. The algorithms are evaluated on a computer running an Apple M4 Pro CPU.}
    \label{fig: FWTH and Dicke Basis Algorithm runtime comparison}
\end{figure}

Fig.~\ref{fig: FWTH and Dicke Basis Algorithm runtime comparison} compares the wall-clock runtimes of the direct FWHT and Dicke-basis evaluations. The runtime variable used in the figure is distinct from the synthesis \(T\)-count \(t(U)\).

\emph{Example ($n$-uniform hypergraphs).} Using the Choi--hypergraph correspondence in Eq.~\eqref{eq:State_op_magic}, we compute the SRE of a single $n$-vertex weighted hyperedge, corresponding to the gate \(CZ_e(\phi)\) with \(|e|=n\).

\begin{theorem}[SRE of $n$-uniform weighted hypergraphs]
\label{thm:complete-uniform-sre}
Let \(n\ge3\), let \(|e|=n\), and let \(M_\alpha^{CZ_e}(\phi)\)
denote the SRE of the normalized Choi state of \(CZ_e(\phi)\). By
Lemma~\ref{lem:choi-hypergraph-duality}, this equals the SRE of the single hyper-edge state \(\ket{H_n(\phi)}\). Then:
\begin{equation*}
M_0^{CZ_e}(\phi)=-n+\log_2 S_n(\phi)
\end{equation*}
where
\begin{equation}
S_{n}(\phi)=
\begin{cases}
2^n, & \phi\in2\pi\mathbb Z,\\[2pt]
2^{2n-1}-2^{n-1}+1,
    & \phi\in\pi+2\pi\mathbb Z,\\[2pt]
2^{2n}-2^n+1, & \phi\notin\pi\mathbb Z.
\end{cases}
\end{equation}
Consequently, \(M_0^{CZ_e}(\phi)=0\) at stabilizer phases
\(\phi\in2\pi\mathbb Z\), whereas
\(M_0^{CZ_e}(\phi)=n-1+o(1)\) at
\(\phi\in\pi+2\pi\mathbb Z\) and
\(M_0^{CZ_e}(\phi)=n+o(1)\) for
\(\phi\notin\pi\mathbb Z\). Furthermore, for every even integer \(\alpha\ge2\),
\begin{equation}
M_\alpha^{CZ_e}(\phi)
=\frac{\alpha}{\alpha-1}
  \frac{2^{-n+2}}{\ln2}(1-\cos\phi)
  +\mathcal O(2^{-2n}).
\label{eq:single-edge-large-n-positive-alpha}
\end{equation}
\end{theorem}

\begin{proof}
The Pauli strings can be separated according to the number of
\(Y\) operators. The \(2^n\) strings containing only \(I\) and \(X\) have nonzero expectation for every phase. Strings with a positive even number of
\(Y\), together with strings containing both \(X\) and \(Z\) but no \(Y\), contribute \(2^{2n-1}-3\cdot2^{n-1}+1\) additional nonzero expectations whenever \(\cos\phi\ne1\). Strings with an odd number of \(Y\) contribute \(2^{2n-1}-2^{n-1}\) additional expectations whenever \(\sin\phi\ne0\). Adding these three contributions proves the claim. For fixed even integer \(\alpha\ge2\), expanding the exact positive-order expression derived in Appendix~\ref{app:single-edge-sre} gives Equation~\eqref{eq:single-edge-large-n-positive-alpha}.
\end{proof}

We briefly discuss how the SRE peaks relate to exact synthesis cost as the qubit number increases. For \(n=2\), direct evaluation gives two maxima of \(M_2^{CZ_e}(\phi)\) at \(\phi=\pi/2\) and \(3\pi/2\), corresponding to \(CS\) and \(CS^\dagger\), respectively. These gates admit exact Clifford+\(T\) synthesis; for example, \(CS=(T\otimes T)\,\mathrm{CNOT}\,(I\otimes T^\dagger)\,\mathrm{CNOT}\), consistent with the bounds from Lemma~\ref{lem:sre-t-count-bound}: \(M_2^{CZ_e}(\pi/2)\leq M_0^{CZ_e}(\pi/2)\leq t(CS)\).

For \(n=3\), the maxima instead occur at phases \(\phi_*\simeq\pm2.31\pmod{2\pi}\). Unlike the \(n=2\) case, these peak-phase gates have no exact Clifford+\(T\) synthesis: their diagonal entry \(e^{i\phi_*}\) lies outside \(\mathbb{Z}[1/\sqrt{2},i]\) \cite{Giles/Exact_Clifford_T_synthesis/2013}. At large \(n\), however, Eq.~\eqref{eq:single-edge-large-n-positive-alpha} favors \(\phi=\pi\) at leading order. The resulting unweighted \(CZ_e\) gate is exactly synthesizable by Clifford+\(T\), for example using Toffoli gates and clean ancillas for general \(n\).

\section{Applications}

\subsection{Numerical evaluation of the $\alpha=2$ SRE}

\begin{figure*}[t]
    \centering
    \includegraphics[width=0.8\linewidth]{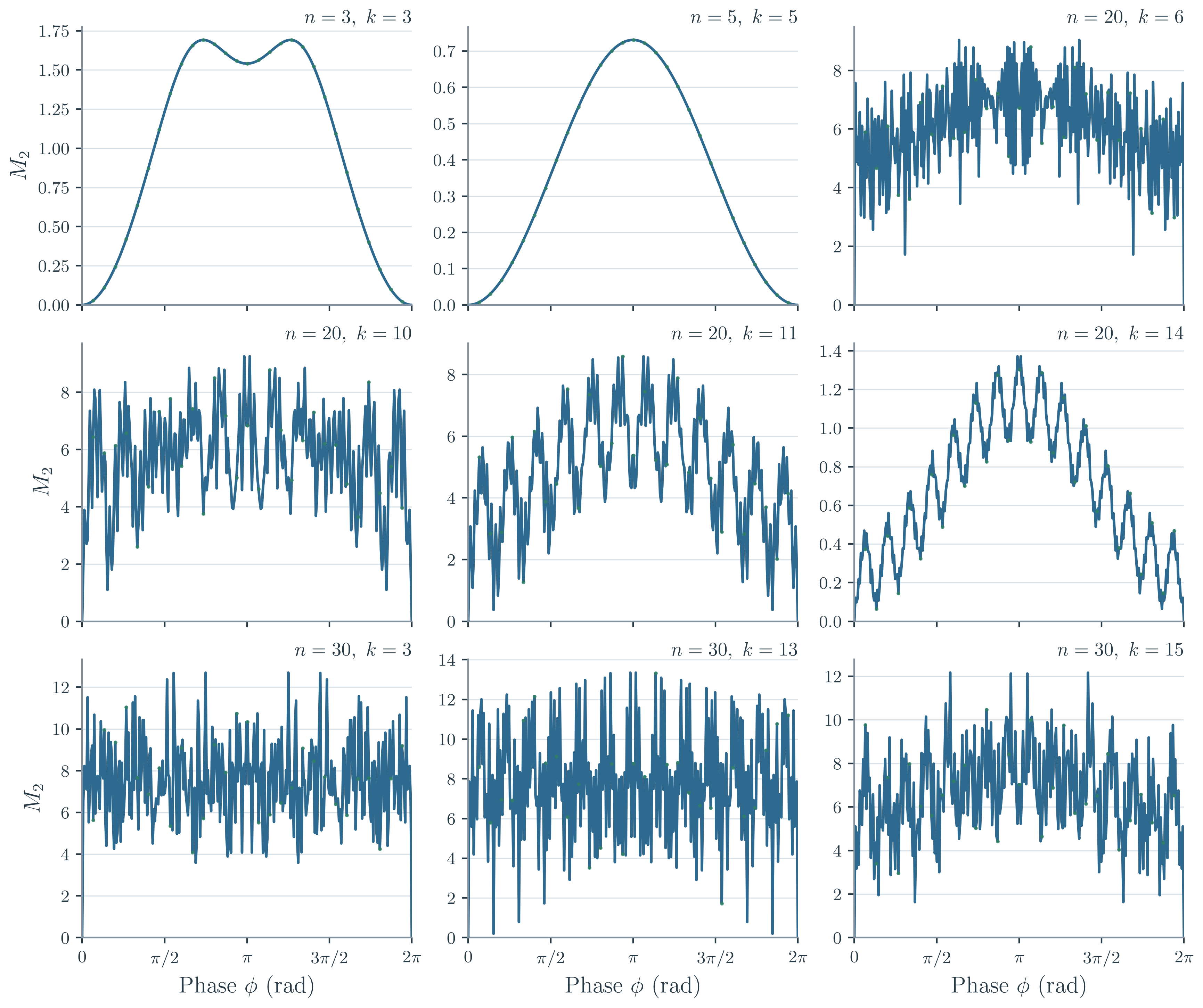}
    \caption{Phase profiles of the second SRE, \(M_2(\ket{H_{n,k}(\phi)})\), for selected complete \(k\)-uniform weighted hypergraph states. Each profile uses 300 equally spaced phase points in \(\phi\in[0,2\pi]\).}
    \label{fig: selected k uniform complete hypergrahphs}
\end{figure*}

As pointed out in the previous section, permutation symmetry allows the efficient evaluation of the $\alpha=2$ SRE for complete uniform hypergraph states via the FastSRE algorithm in \ref{alg:fast_sre_symmetric_dicke}. In this section, we present the SRE profiles for hypergraph states up to 20 qubits. A number that will be otherwise extremly resoruce intensive to evaluate using standard FWHT techniques.

\subsubsection{Single CZ gate SRE}

\begin{figure}[h]
    \centering
    \includegraphics[width=0.8\columnwidth]{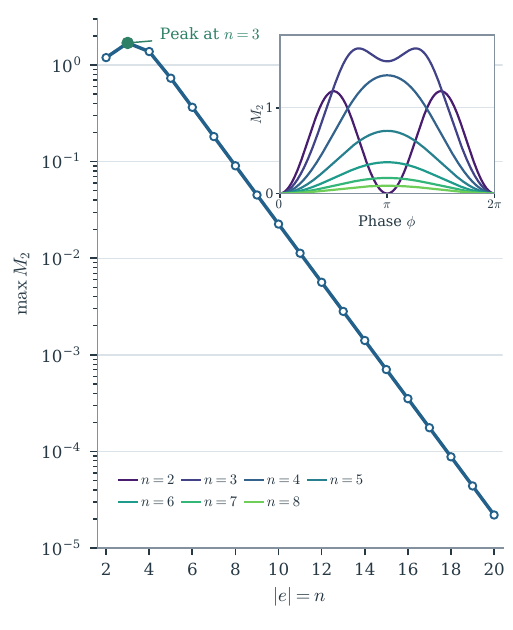}
    \caption{
    Second SRE, \(M_2\), for the single-edge weighted hypergraph state \(\ket{H_n(\phi)}\). The main panel shows the largest value sampled over 300 equally spaced phases on $[0,2\pi]$ for $2\leq n\leq20$. The inset shows phase profiles for $2\leq n\leq8$ from \eqref{eq: M_2 Magic for CZ gates}.}
    \label{fig: max qubit for controlled Z gates}
\end{figure}

We start our numerical exploration with complete $n$-uniform hypergraphs, namely the ones generated by the application of a single $CZ_{n}$ gate, \emph{e.g.} $\ket{H_{n}}=CZ_{n}\ket{+}^{\otimes n}$. Although for $|e| \geq 2$, the weighted $CZ_{e}(\phi)$ gates are non-Clifford, Fig.~\ref{fig: max qubit for controlled Z gates} shows that there is a global maxima located at $|e|=3$ in their associated SRE peak value. This maxima is followed by an exponentially decrease in the peak SRE value that can be explained from the fact that as the number of hyperedges increases, $(CZ_e(\phi)$ gets close, in normalized Frobenius norm, to the identity.

\subsubsection{SRE phase profile for complete uniform hypergraph states}

Fig.~\ref{fig: selected k uniform complete hypergrahphs} shows selected complete \(k\)-uniform hypergraphs. For a complete uniform hypergraph, the phase coefficient \(\beta_n^w\) (defined in Appendix \ref{app : hypergraph states in the dicke Basis}) changes the phase of a computational basis amplitude \(\ket{x}\) only if its Hamming weight satisfies \(|x|\geq k\). Thus, \(n-k+1\) Hamming-weight sectors can carry nonzero phase, a count that decreases by one each time \(k\) increases by one at fixed \(n\). The number of distinct complex phases can be smaller when coefficients coincide modulo \(2\pi\). For example, the 20-qubit complete 6-uniform and 14-uniform states have 15 and 7 Hamming-weight sectors, respectively, that can acquire a nonzero phase. Fig.~\ref{fig: selected k uniform complete hypergrahphs} illustrates the corresponding difference in phase dependence on the phase.

\subsubsection{Peak SRE distribution for complete uniform hypergraph states}

\begin{figure}[h!]
    \centering
    \includegraphics[width=0.85\linewidth]{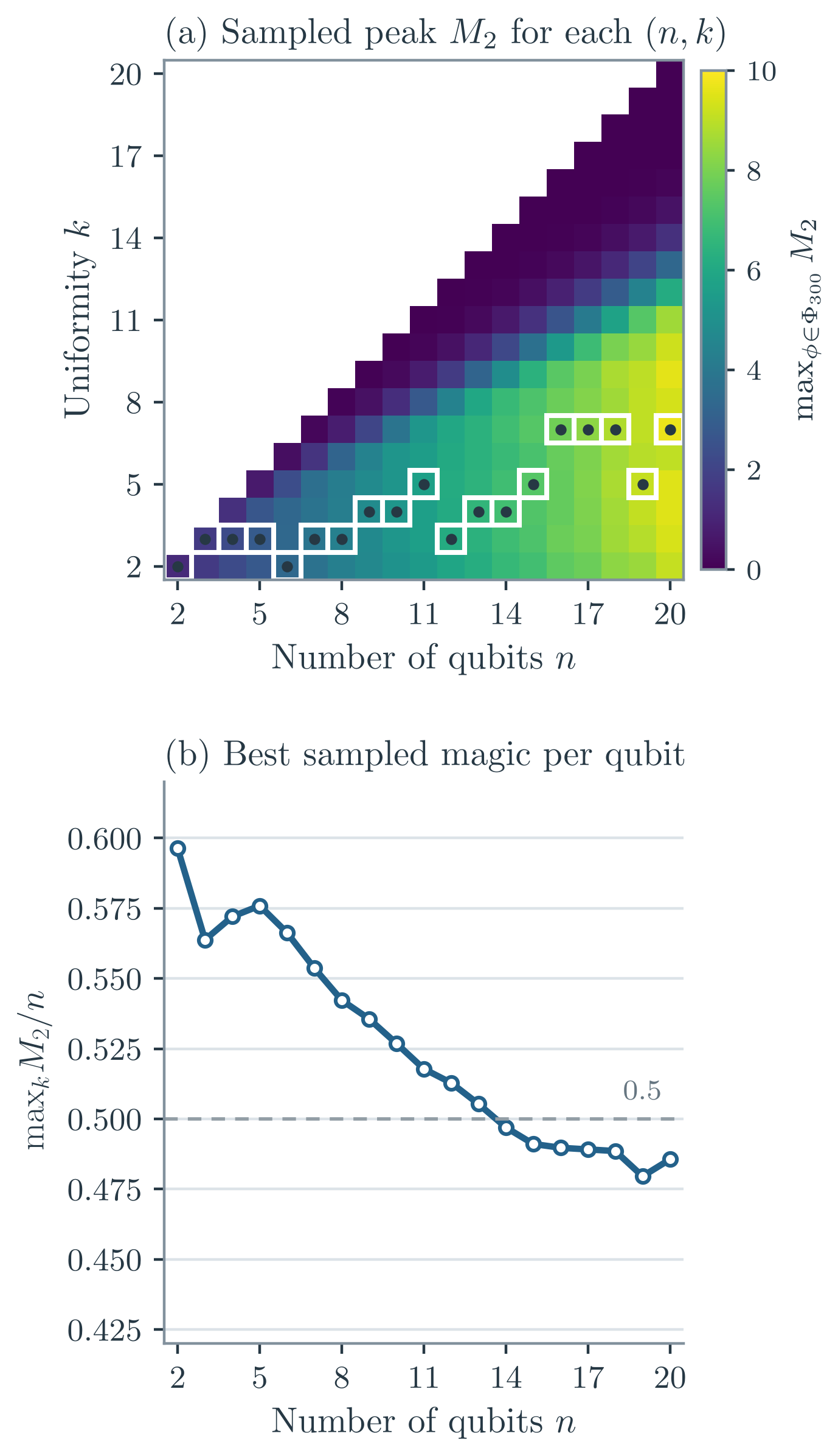}
    \caption{Sampled phase maxima for complete \(k\)-uniform weighted hypergraphs with \(2\leq n\leq 20\). (a) Peak \(M_2\) for every available \((n,k)\), with outlined cells marking the maximizing \(k\) at each \(n\). White cells have \(k>n\) and do not represent hypergraphs. (b) Largest sampled peak divided by \(n\); the dashed line marks \(0.5\) as a visual reference. }
    \label{fig: magic of complete uniform hypergraphs for 20 qubits}
    
\end{figure}

The maximum (peak) SRE value of a complete uniform hypergraph reflects the competence between two-terms: On the one hand, the number of hyperedges, and on the other the individual contribution of each $CZ_{|e|}$ gate. The number of hyperedges $\binom{n}{k}$ is largest near $k \approx n/2$, while the sampled single-edge peak is largest at $k=3$ and then decreases with $k$. Across the phase grid, the maximizing $k$ lies below $n/2$ for every sampled $n\geq6$ shown in Fig.~\ref{fig: magic of complete uniform hypergraphs for 20 qubits}.
Finally, in the supplemental material, we present the same profiles but for non-uniform hypergraph states where our efficient algorithm isn't applicable and we are only able to get up to five qubits.

\subsection{Magic of Quantum Fourier Transform (QFT)}

The Quantum Fourier Transform (QFT) is one of the fundamental primitives in many-quantum  algorithms \cite{Nielsen/Quantum_computation_information/2010,Kitaev/QSP/1995,Shor/shors_algo/1997,Brassard/Amplitude_estimation/2002,Abrams/Quantum_eigenvalues/1999,Jordan/Quantum_gradient/2005,Harrow/Quantum_linear_systems/2009}. Here, we compute the SRE of the QFT unitary. The basic picture is summarized in Fig.~\ref{fig: intro figure - main findings}, and is given by the following proposition:

Let \(A\) and \(S\) denote the ancilla and system registers, respectively, with matched qubits \(A_v\) and \(S_v\). For each pair, define the normalized Bell state \(\ket{\Phi^+}_{A_vS_v}=(\ket{00}_{A_vS_v}+\ket{11}_{A_vS_v})/\sqrt{2}\).

\begin{Proposition}[QFT as a weighted graph state]
\label{Prop:QFT_Weighted_duality}
The normalized Choi state \( |\mathrm{QFT}_n\rangle\rangle=(\mathbb{I}_A^{\otimes n}\otimes\mathrm{QFT}_n)\ket{\Phi^+}_{AS}^{\otimes n}\) of the \(2^n\)-dimensional unitary \(\mathrm{QFT}_n\), which acts on \(S\), has the following complete bipartite weighted graph-state representation:
\begin{equation*}
    |\mathrm{QFT}_n\rangle\rangle =\prod_{v,z=1}^{n}CZ_{A_v,S_z}\left(2\pi\frac{2^{n}}{2^{v+z}}\right) \ket{+}_A^{\otimes n}\ket{+}_S^{\otimes n}
\end{equation*}
\end{Proposition}

\begin{proof}
    The proof is left to the supplemental material.
\end{proof}

The weighted graph associated with the Choi state \(|\mathrm{QFT}_n\rangle\rangle\) in the previous proposition is an instance of the edge-dependent phase map in Definition~\ref{def:weighted-hypergraph}, \emph{i.e.}, edges with \(v+z\le n\) act as the identity while those with \(v+z=n+1\) are two-qubit \(CZ\) phase gates.

The SRE for the QFT state $| {\rm QFT}_{n} \rangle\rangle$ (normalized by the SRE of the $T$-gate Choi state $|T\rangle\rangle$) is evaluated numerically and shown in Table.~ \ref{tab: qft magic resource}. We also introduce the engineering (or architectural) count, defined as the cumulative sum of the SRE of each gate over the magic of individual T-gates. To study the architectural bottleneck of the quantum circuit model for the QFT, we will strictly consider the controlled-\(R_k\) gate's intrinsic resource, captured by the SRE. 

\begin{table}[htpb]
\caption{\label{tab: qft magic resource}%
$\alpha=2$ SRE for the QFT Choi state. 
}
\begin{ruledtabular}
\begin{tabular}{lccc}
\textrm{$n$}&
\textrm{$M_{2}(|{\rm QFT}_{n}\rangle \rangle)$}&
\textrm{$M_{2}(|{\rm QFT}_{n}\rangle \rangle)/M_{2}(|T\rangle \rangle)$} &
\textrm{Architectural-T-Count\footnote{Total Gate Magic / T-gate magic}}\\
\colrule
2 &1.1926 & 2.8736 & 2.8736 \\
3 & 2.1420 & 5.1610 & 7.1295 \\
4 & 2.9159 & 7.0256 & 11.7743 \\
5 & 3.6232 & 8.7299 & 16.5187 \\ 
6 & 4.3082 & 10.3803 & 21.2882 \\
7 & 4.9861 & 12.0135 & 26.0639 \\
8 & 5.6617 & 13.6415 &  30.8413 \\ 
\end{tabular}
\end{ruledtabular}
\end{table}

From the resource theory of magic point of view, the previously introduced Resource T count corresponds to a lower bound for the state $t$-count of $|{\rm QFT}_{n} \rangle\rangle$, namely
\begin{equation*}
    t(|{\rm QFT}_{n} \rangle\rangle) \geq  \frac{M_{2}(|{\rm QFT}_{n} \rangle\rangle)}{M_{2}(|T \rangle\rangle)}.
\end{equation*}
This follows from the sub-additivity of the SRE \cite{Leone/Stabilizer_Renyi_entropy/2022}.
The SRE of the ${\rm QFT}_{n}$ Choi state quantifies the magic retained by the complete transform; its ratio to single-\(T\) magic lower-bounds the state \(T\)-count when a finite exact Clifford+\(T\) synthesis exists. Table~\ref{tab: qft magic resource} shows that the sum of the individual gate SREs, normalized in the same way, matches this ratio at \(n=2\) and exceeds it for \(n\geq3\), with a larger increase over the displayed range. This architectural quantity is a gate-by-gate resource proxy: non-Clifford gates can cancel or combine into Clifford ones when the circuit is synthesized as a whole. It remains useful for a modular implementation in which each controlled rotation is synthesized separately to a chosen accuracy, although the actual cost depends on synthesis precision and hardware. Thus, the resource assigned to the component gates can exceed the SRE value retained by the complete QFT unitary.

\subsection{Stabilizer Work of complete hypergraph states}

To set our work into a broader scope, in this section we explore the non-stabilizerness of complete hypergraph states through the lenses of a different magic monotone, concretely the recently introduced stabilizer work:

\begin{definition}[Stabilizer Work 
\cite{Salazar/Stabilizer_work/2026}]
\label{Ref:Stab_work}
Given the list of Pauli expectations of a given state $\Xi(\psi)$, we define the Stabilizer Partition function as 
\begin{equation}
    \mathcal{Z}_{\beta}^{c}(\psi)=e^{-\beta}\sum_{x \in \Xi(\psi)}\cosh{\beta x} -4^{n}e^{-\beta}
\end{equation}
The Stabilizer work is defined as the thermodynamical Free energy associated with this partition function taken by reference state an Stabilizer one, namely 
\begin{equation}
    \mathcal{W}_{\beta}(\psi)=\log\mathcal{Z}^{c}_{\beta}({\rm Stab})-\log\mathcal{Z}_{\beta}^{c}(\psi)
\end{equation}
Similarly to the SRE, the stabilizer work is also a valid and efficiently computable monotone for the resource theory of magic. With the advantage carrying a direct operational interpretation in terms of measuring the closest stabilizer state that approximate in fidelity a given target one.  
\end{definition}
In the supplemental material we provide explicit closed formulas for the stabilizer work in the case of complete hypergraph states $\ket{H_{n}}$. Here we show a concrete application in the setup of statbilizer approximation for hypergraph states.

\begin{lemma}[Closest Stabilizer approximation to $\ket{H_{n}(\phi)}$]
\label{lemm:Stab_fidelity_complete_uniform}

Given a pure state $\psi$, we define the stabilizer fidelity $F_{\rm Stab}(\psi)$ as the fidelity with the closest stabilizer pure state, namely $F_{\rm Stab}(\psi)=\max_{\ket{s}\in{\rm STAB}}\left|\braket{s|\psi}\right|^2$.
In the case of a complete uniform hypergraph state $\ket{H_{n}(\phi)}$, the following holds
\begin{align}
\label{eq:single-edge-stabilizer-fidelity-bound}
    F_{\rm Stab}\!\left(H_n(\phi)\right)
    &\leq 1-\frac{1}{2}\delta_{n,\phi}(\beta)^2 \;\; 
     \forall \;\; \beta \geq 0.
\end{align}
Where $\delta_{n,\phi}$ is given by,
\begin{align}
\delta_{n,\phi}(\beta)
&=\frac{\cosh\beta-1}{\beta\sinh\beta}\,
2^{-\mathcal W_\beta(H_n(\phi))}\mathcal W_\beta(H_n(\phi)) \nonumber \\ 
&=\frac{2(1-\cos\phi)}{d_n\ln 2}
 \left(1-\frac{\beta}{\sinh\beta}\right)
 +\mathcal O(d_n^{-2}),
\end{align}
and $\mathcal{W}_{\beta}(\psi)$ denotes the stabilizer work. The tightest finite-$n$ upper bound follows by optimizing \eqref{eq:single-edge-stabilizer-fidelity-bound} over $\beta$.
\end{lemma}

\begin{proof}
    Follows directly from Proposition~9 in \cite{Salazar/Stabilizer_work/2026} together with \eqref{eq:stabilizer_work_complete_hypergraph}.
\end{proof}

\begin{figure}[h!]
    \centering
    \includegraphics[width=0.48\textwidth]{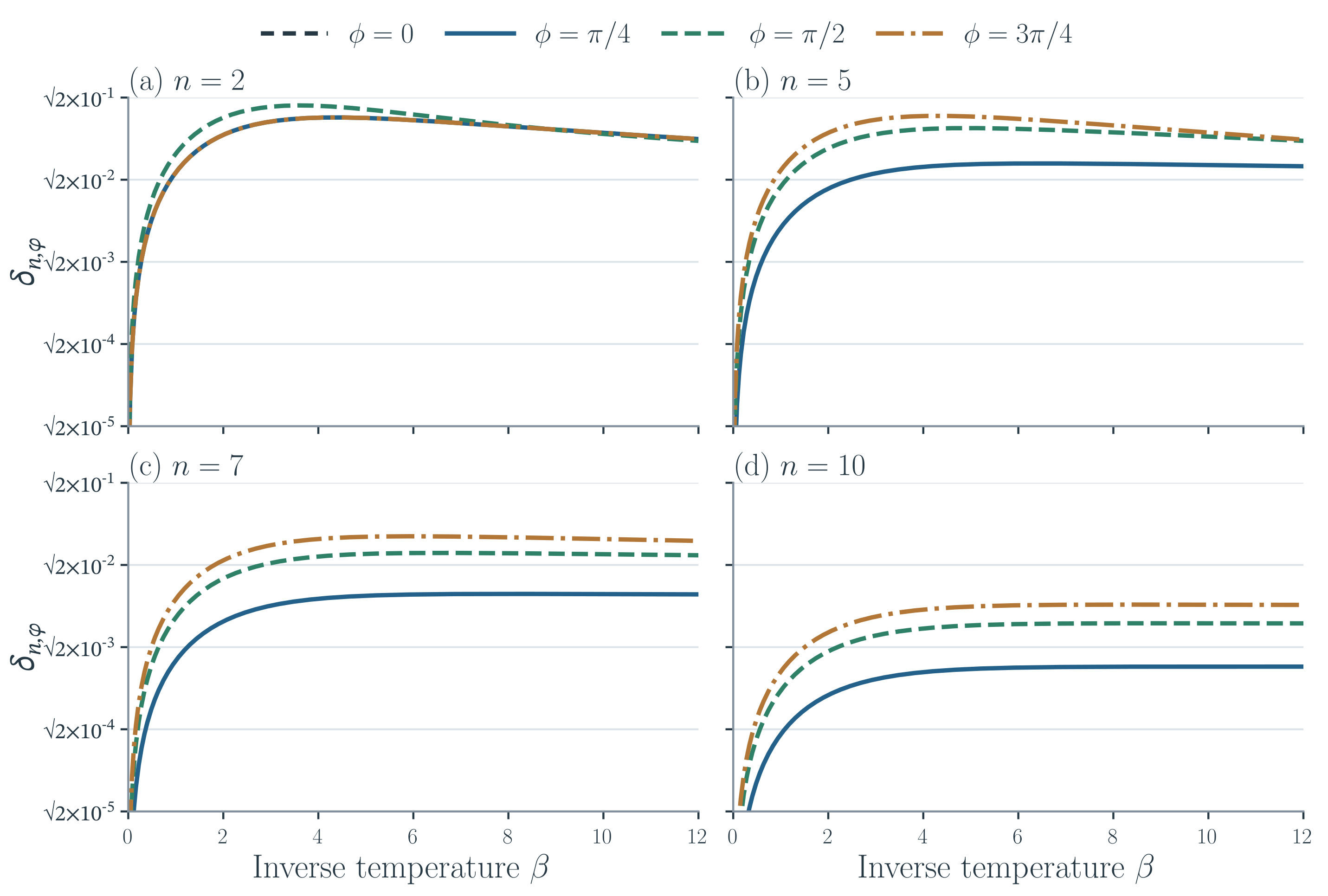}
    \caption{The coefficient \(\delta_{n,\phi}(\beta)\), plotted on a logarithmic vertical scale for \(n\in\{2,5,7,10\}\) and \(\phi\in\{0,\pi/4,\pi/2,3\pi/4\}\). By Eq.~\eqref{eq:single-edge-stabilizer-fidelity-bound}, the gap between unity and the closest-stabilizer fidelity of \(\ket{H_n(\phi)}\) is at least \(\delta_{n,\phi}(\beta)^2/2\). Maximizing each curve over the displayed range \(\beta\in[0,12]\) gives the tightest upper bound on stabilizer fidelity in that range. For \(\phi=0\), \(\delta_{n,\phi}\) vanishes and has no finite position on the logarithmic axis.}
    \label{fig:single-edge-stabilizer-fidelity-bound}
\end{figure}

\section{Discussion and Concluding Remarks}

In this letter, we have studied the magic of weighted hypergraph states $\ket{H(\phi)}=U_{H(\phi)}\ket{+}^{\otimes n}$. By exploiting permutation symmetry in complete common-phase $k$-uniform families, our classical algorithm evaluates their Pauli-spectrum moments and SRE in $O(n^7)$ time, avoiding explicit enumeration of $4^n$ Pauli strings. The Choi-state correspondence connects these state calculations to the magic of the associated hypergraph unitaries and, when exact Clifford+$T$ synthesis exists, to lower bounds on their $T$-count.

The same Pauli-class structure yields an analytic expression for the stabilizer work of a single weighted hyperedge and a bound on its stabilizer fidelity, relating our SRE analysis to another magic monotone. We also use the weighted-graph representation of the QFT Choi state to evaluate its SRE and compare the magic of the full transform with a gate-by-gate resource estimate. Together, these applications motivate the study of broader weighted hypergraph families beyond the permutation-symmetric, single-phase setting.

A broader category of weighted hypergraphs includes mixed-phase or random weighted hypergraph states. We see this structure in the Choi state of the QFT, which takes the form of a complete bipartite weighted graph. Its edge phases depend on the sum \(v+z\) of the ancilla and system vertex indices. A systematic study of these more general weighted hypergraphs remains for future work.

\begin{acknowledgments}
We wish to acknowledge the funding from MIT MISTI and the Centre for Quantum Technologies that made the research and writing of this paper possible. WES is supported by the NQSS/CQT scholarship. Additionally, we acknowledge the use of the AI models Gemini 3.1 Pro and GPT 5.6 to assist with mathematical exploration and formatting of this paper. All concepts suggested by the models were critically evaluated, modified, and extended upon by the authors, who bear ultimate responsibility for the published work. KLC acknowledges support from the National Research Foundation and the Ministry of Education Singapore.

\end{acknowledgments}

\nocite{*}

\bibliography{bibliography}

\appendix
\clearpage 
\onecolumngrid 

\begin{center}
  \textbf{\large Supplemental Material for ``Lower bounds on the $T$-count of Weighted Hypergraph States"} \\[0.5cm]
  Fansen Candra Funata,$^{1,2}$ William E. Salazar,$^2$ and Kwek Leong Chuan$^{2,3,4,5}$ \\
  \textit{\small $^1$Massachusetts Institute of Technology, EECS Department} \\
  \textit{\small $^2$Centre for Quantum Technologies (CQT)}\\
  \textit{\small $^3$MajuLab, CNRS-UNS-NUS-NTU International Joint Research Unit, Singapore UMI 3654, Singapore}\\
  \textit{\small $^4$Quantum Science and Engineering Centre (QSec) and Electrical and Electronics Engineering, Nanyang Technological University, 50 Nanyang Ave, Singapore 639798}\\
  \textit{\small $^5$National Institute of Education, Nanyang Technological University, Singapore 637616, Singapore}
  
\end{center}

\vspace{1cm}

\setcounter{equation}{0}
\setcounter{figure}{0}
\setcounter{table}{0}
\setcounter{page}{1}

\makeatletter
\renewcommand{\theequation}{S\arabic{equation}}
\renewcommand{\thefigure}{S\arabic{figure}}
\renewcommand{\thetable}{S\arabic{table}}
\renewcommand{\bibnumfmt}[1]{[S#1]}
\renewcommand{\citenumfont}[1]{S#1}
\makeatother
\section{Proofs and Supporting Lemmas}
\label{app: Proof_lemmas}

\subsection{Hypergraph States in the Dicke Basis}\label{app : hypergraph states in the dicke Basis}

Dicke states are invariant under qubit permutations and form an orthonormal
basis of the totally symmetric subspace. For an $n$-qubit system, the Dicke state $\ket{D_n^w}$ of Hamming weight $w$ is the normalized uniform superposition of all computational-basis strings containing exactly $w$ ones, namely
\begin{equation}
\ket{D_n^w}
=\frac{1}{\sqrt{\binom{n}{w}}}
\sum_{\substack{x\in\{0,1\}^n\\|x|=w}}\ket{x}.
\end{equation}
Here, $|x|$ denotes the Hamming weight of the bit string $x$. More generally, permutation symmetry is preserved even when the hypergraph contains complete layers of different uniformities. Let $K\subseteq\{1,\ldots,n\}$ be the uniformity set: for every $r\in K$, the hypergraph contains every $r$-vertex edge. Assign the same phase $\phi$ to every edge. Then, the associated weighted hypergraph state can be written in the computational basis as
\begin{equation}
\ket{H_{n,K}(\phi)}
=\frac{1}{2^{n/2}}
\sum_{x\in\{0,1\}^n}
e^{i\phi\left(\sum_{r\in K}\binom{|x|}{r}\right)}\ket{x},
\end{equation}
Indeed, a bit string $x$ of weight $|x|=w$ contains exactly $\binom{w}{r}$ occupied
subsets of size $r$, and hence acquires one phase from each of those hyperedges.
All computational-basis strings with the same Hamming weight have the same amplitude. Grouping them by weight therefore gives the Dicke-basis expansion
\begin{equation}
\ket{H_{n,K}(\phi)}
=\frac{1}{2^{n/2}}
\sum_{w=0}^{n}\sqrt{\binom{n}{w}}\,
e^{i\phi\left(\sum_{r\in K}\binom{w}{r}\right)}\ket{D_n^w}
=\sum_{w=0}^{n}\beta_n^w\ket{D_n^w}.
\label{hypergraph dicke basis}
\end{equation}

%
Thus, $\ket{H_{n,K}(\phi)}$ is represented by the $(n+1)$ Dicke coefficients $\beta_{n}^{w}$ rather than the \(2^n\) computational-basis amplitudes. For a complete $k$-uniform hypergraph with $K=\{k\}$, the coefficient is explicitly $\beta_n^w=2^{-n/2}\sqrt{\binom{n}{w}}\,e^{i\phi\binom{w}{k}}$.

\subsection{SRE in the Dicke Basis (Fast SRE)}

To compute the SRE of an \(n\)-qubit system, we need an efficient way to
calculate the Pauli expectations \(\bra{\psi}P\ket{\psi}\). Here we show
that, for an arbitrary permutation-invariant pure state, the exponential
overhead of the SRE evaluation via the FWHT algorithm can be reduced to a
polynomial one. The formalism relies only on permutation symmetry and the
Dicke coefficients of the state; it is not specific to hypergraph states.

The key observation is that the Pauli expectation value of a
permutation-invariant state is unchanged under permutations of the
single-qubit factors in the Pauli string. Therefore, instead of tracking the
position of every single-qubit Pauli operator, it is sufficient to specify
the operator counts
\(\mathbf N=(N_X,N_Y,N_Z,N_I)\), with
\(N_X+N_Y+N_Z+N_I=n\). There are only
\(\binom{n+3}{3}=\mathcal O(n^3)\) valid count tuples, rather than \(4^n\)
individual Pauli strings.

\begin{lemma}[Dicke splitting]
Let the \(n\) qubits be partitioned into four blocks of sizes
\(\mathbf N=(N_X,N_Y,N_Z,N_I)\). An \(n\)-qubit Dicke state of weight \(w\)
decomposes as
\begin{equation}
    \ket{D_n^w}
    =
    \sum_{\substack{0\le n_A\le N_A,\ A\in\{X,Y,Z,I\}\\
                    n_X+n_Y+n_Z+n_I=w}}
    \sqrt{
      \frac{
        \binom{N_X}{n_X}\binom{N_Y}{n_Y}
        \binom{N_Z}{n_Z}\binom{N_I}{n_I}
      }{\binom{n}{w}}
    }
    \ket{D_{N_X}^{n_X}}\otimes
    \ket{D_{N_Y}^{n_Y}}\otimes
    \ket{D_{N_Z}^{n_Z}}\otimes
    \ket{D_{N_I}^{n_I}}.
    \label{decomposed dicke state}
\end{equation}
The sum runs over all block weights that add up to the original weight
\(w\).
\end{lemma}

For each count tuple, we choose the representative
\begin{equation}
    P_{\mathbf N}
    =
    X^{\otimes N_X}\otimes Y^{\otimes N_Y}
    \otimes Z^{\otimes N_Z}\otimes I^{\otimes N_I}.
\end{equation}
The \(X\) and \(Y\) blocks flip their corresponding block weights, whereas
the \(Z\) and identity blocks leave them unchanged. Using
\(Y\ket0=i\ket1\) and \(Y\ket1=-i\ket0\), the accumulated phase is
\(i^{N_Y}(-1)^{n_Y+n_Z}\).

\begin{lemma}[Dicke matrix element]
For the representative \(P_{\mathbf N}\), the matrix element between two
Dicke states is
\begin{equation}
\label{eq:dicke-matrix-element}
    \bra{D_n^{w'}}P_{\mathbf N}\ket{D_n^w}
    =\frac{i^{N_Y}}{\sqrt{\binom{n}{w}\binom{n}{w'}} }
    \sum_{\substack{0\le n_A\le N_A,\ A\in\{X,Y,Z,I\}\\
                    n_X+n_Y+n_Z+n_I=w\\
                    w'=w+N_X+N_Y-2(n_X+n_Y)}}
    (-1)^{n_Y+n_Z}
    \binom{N_X}{n_X}\binom{N_Y}{n_Y}
    \binom{N_Z}{n_Z}\binom{N_I}{n_I}.
\end{equation}
In particular, the matrix element is nonzero only when the block weights
satisfy
\begin{equation}
    w'=w+N_X+N_Y-2(n_X+n_Y).
    \label{transformed weight equation}
\end{equation}
\end{lemma}

\begin{proof}
Applying \(P_{\mathbf N}\) to the decomposition in
Equation~\eqref{decomposed dicke state} maps the block weights to
\[
  (n_X,n_Y,n_Z,n_I)
  \longmapsto
  (N_X-n_X,N_Y-n_Y,n_Z,n_I)
\]
and contributes the phase \(i^{N_Y}(-1)^{n_Y+n_Z}\). Orthogonality of the
Dicke basis gives the transformed-weight condition. Multiplying the ket and
bra splitting coefficients then gives
Equation~\eqref{eq:dicke-matrix-element}.
\end{proof}

The previous two lemmas depend only on the Dicke basis and the operator counts. We can therefore apply them to any permutation-invariant pure state. This leads to the following result for the SRE of permutation invariant states.

\begin{theorem}[SRE of permutation-invariant states]
\label{thm:dicke-basis-sre-formulation}
Let $\ket{\psi}=\sum_{w=0}^{n}\beta_n^w\ket{D_n^w}$ be an $n$-qubit permutation-invariant state. Then, the Pauli expectation $\braket{\psi|P_{\mathbf N}|\psi}$ is given by
\begin{equation}
\label{eq:dicke-pauli-class-expectation}
\begin{aligned}
    E_{\mathbf N}(\psi)
    :=\bra{\psi}P_{\mathbf N}\ket{\psi}={}&
    i^{N_Y}
    \sum_{w=0}^{n}
    \sum_{\substack{0\le n_X\le N_X,\ 0\le n_Y\le N_Y\\
                    0\le n_Z\le N_Z\\
                    0\le w-n_X-n_Y-n_Z\le N_I\\
                    0\le w'\le n}}
    (-1)^{n_Y+n_Z}
    \frac{\overline{\beta_n^{w'}}\beta_n^w}{
      \sqrt{\binom{n}{w}\binom{n}{w'}}
    }
    \binom{N_X}{n_X}\binom{N_Y}{n_Y}
    \binom{N_Z}{n_Z}
    \binom{N_I}{w-n_X-n_Y-n_Z},
\end{aligned}
\end{equation}
where
\[
    N_I=n-N_X-N_Y-N_Z,
    \qquad
    w'=w+N_X+N_Y-2(n_X+n_Y).
\]
Furthermore, all Pauli strings with the same operator counts have the same expectation value. There are $ \mu_{\mathbf N}= \frac{n!}{N_X!N_Y!N_Z!N_I!}$ such strings. Define
\begin{equation}
\begin{aligned}
    Q_\alpha(\psi)
    &:={}
    \sum_{P\in\mathcal P_n}
    \begin{cases}
      \mathbf 1[\bra\psi P\ket\psi\ne0], & \alpha=0,\\[2pt]
      |\bra\psi P\ket\psi|^{2\alpha}, & \alpha>0
    \end{cases}\\
    &={}
    \sum_{\substack{N_X,N_Y,N_Z\ge0\\
                     N_X+N_Y+N_Z\le n}}
    \mu_{\mathbf N}
    \begin{cases}
      \mathbf 1[E_{\mathbf N}(\psi)\ne0], & \alpha=0,\\[2pt]
      |E_{\mathbf N}(\psi)|^{2\alpha}, & \alpha>0.
    \end{cases}
\end{aligned}
\label{eq:grouped-pauli-moment}
\end{equation}
With $ \mathbf 1[\cdots]$ the indicator function. For \(\alpha\ge0\), \(\alpha\ne1\), the SRE is $M_\alpha(\psi)=\frac{1}{1-\alpha}\log_2\!\left(2^{-n}Q_\alpha(\psi)\right)$. At any fixed R\'enyi index $\alpha$, the complete calculation requires
\(\mathcal O(n^7)\) operations.
\end{theorem}

\begin{proof}
Permutation invariance groups the Pauli strings into
\(\binom{n+3}{3}=\mathcal O(n^3)\) count classes. For each class, equation~\eqref{eq:dicke-pauli-class-expectation} contains at most \(\mathcal O(n^4)\) terms: one sum over \(w\) and three independent block
weights. Hence, all class expectations and the complete Pauli moment can be evaluated in \(\mathcal O(n^7)\) arithmetic operations. At \(\alpha=0\), exact evaluation assumes exact representation and zero testing of the class
expectations.
\end{proof}

\begin{corollary}[Complete weighted hypergraph states]
Let \(\ket{H_{n,K}(\phi)}\) be an \(n\)-qubit complete weighted hypergraph state with uniformity set \(K\). Since this state is permutation invariant, Theorem~\ref{thm:dicke-basis-sre-formulation} applies
directly with
\begin{equation}
    \beta_n^w=\frac{1}{2^{n/2}}\sqrt{\binom{n}{w}}\,
    e^{i\phi\left(\sum_{r\in K}\binom{w}{r}\right)}.
\end{equation}
Thus, its SRE can be evaluated in \(\mathcal O(n^7)\) arithmetic operations at any fixed R\'enyi index. In particular, for a complete \(k\)-uniform hypergraph (\(K=\{k\}\)) we have $\beta_n^w=\frac{1}{2^{n/2}}\sqrt{\binom{n}{w}}\, e^{i\phi\binom{w}{k}}.$

\end{corollary}

\subsection{SRE for \(n\)-qubit \(n\)-Uniform Weighted Hypergraphs (Theorem.~\ref{thm:complete-uniform-sre})}
\label{app:single-edge-sre}

An \(n\)-qubit complete, $n$-uniform weighted hypergraph state $\ket{H_n(\phi)}$ can be written as
\begin{equation}
    \ket{H_{n}(\phi)}= CZ_{n}(\phi)\ket{+}^{\otimes n} =\left(\ket{+}^{\otimes n} + \left(\frac{e^{i\phi} - 1}{\sqrt{2}^n} \right)\ket{1}^{\otimes n}\right) = \left(\ket{+}^{\otimes n} + \beta\,\ket{1}^{\otimes n}\right).
    \label{eq: hypergraph in generic basis}
\end{equation}
Therefore, its expectation over an arbitrary string $P$ reads
\begin{eqnarray}
    \bra{H_{n}(\phi)}P\ket{H_{n}(\phi)} &=& \bra{+}^{\otimes n} P\; \ket{+}^{\otimes n}
    +\beta \bra{+}^{\otimes n}P\; \ket{1}^{\otimes n}+ \overline{\beta} \bra{1}^{\otimes n} P \;\ket{+}^{\otimes n}+|\beta|^2\bra{1}^{\otimes n} P\; \ket{1}^{\otimes n}.
    \label{eq: pauli expectation for Cnz gates}
\end{eqnarray}
Now, from equation \eqref{eq: pauli expectation for Cnz gates}, we can infer that single Pauli permutations in $P$ will not yield a different output. This implies that it is possible to know the effect of the Pauli string by simply counting the number of single Pauli operators \(X, Y, Z, I\) present in the string. 

Secondly, we notice that some terms in the expression will only yield non-zero values if certain conditions are fulfilled. 
\begin{enumerate}
    \item The first term \(\bra{+}^{\otimes n} P\; \ket{+}^{\otimes n}\) is non-zero and evaluates to 1 only if the Pauli string is strictly made up of \(\{I, X\}\) single qubit Paulis.
    \item The fourth term \(|\beta|^2\bra{1}^{\otimes n} P\; \ket{1}^{\otimes n}\) is non-zero and evaluates to \(|\beta |^2\) only if the Pauli string is strictly made up of \(\{I, Z\}\) single qubit Paulis.
    \item In the presence of \(Y\) operators, the first and fourth terms evaluate to zero and the expectation value comes strictly from the second and third term
    \item The state is normalized; therefore, the Pauli \(I^{\otimes n}\) has an expectation value of 1. 
\end{enumerate}
Next, we consider the sum of the second and third terms. Let \(N_X,N_Y,N_Z,\) and \(N_I\) count the corresponding operators in the Pauli string \(P\). This sum is
\begin{equation}
    \textrm{sum}_{23}= \frac{\beta}{\sqrt{2}^n}\,(-i)^{N_Y}\,(-1)^{N_Z}
    + \frac{\overline{\beta}}{\sqrt{2}^n}\,(i)^{N_Y}\,(-1)^{N_Z}
    \label{eq: sum for pauli 23}
\end{equation}
The overbar denotes complex conjugation of \(\beta\). To simplify the expression, we consider even and odd \(N_Y\) separately:
\begin{equation}
    \textrm{sum}_{23} = \begin{cases}
  \frac{2\left(\cos\phi - 1\right)}{2^n}(-1)^{N_Z+\frac{N_Y}{2}} & \text{if } N_Y \equiv0  \, \mod 2 \\
  \frac{2\sin\phi}{2^n} (-1)^{N_Z+\frac{N_Y-1}{2}} & \text{if } N_Y \equiv1  \, \mod 2
\end{cases}
\end{equation}
Over the whole set of Pauli strings, each of the four cases enumerated will show up at different counts. There are \(2^n -1\) ways to each construct \(\{I,X\}\) and \(\{I,Z\}\) strings. \(I^{\otimes n}\) appears exactly once, while all other strings that include \(Y\) should appear \(4^n -2^{n+1} +1\) times.

The counting for \(Y\) can be derived by considering another formulation of the Pauli string \(P = X^aZ^b\), where \(a\) and \(b\) are bitstrings \(\{0,1\}^{\otimes n}\). To obtain a single \(Y = i XZ\) operator, \(a\) must be non-zero; hence, there are exactly \(2^n - 1\) ways to construct \(a\). Subsequently, the dot product must be \(a \cdot b \equiv 1 \mod 2\) for odd cases and \(a \cdot b \equiv 0 \mod 2\) for even cases. For any fixed \(a\), there are exactly \(2^{n}\) ways to choose \(b\), and each of the \(2^{n-1}\) choices will give odd and even results respectively. Therefore the strings \(\{I,X,Y_{odd},Z\}\) will appear \(\left(2^n -1\right) \frac{2^n}{2}\) times and the strings \(\{I,X,Y_{even},Z\}\) will appear \(\left(2^n -1\right) \left(\frac{2^n}{2} -1\right)\), after accounting for the 0 bitstring of \(b\) in the even case. 

To calculate the second SRE \(M_2(\ket{H_n(\phi)})\), one evaluates \(\sum_{P\in\mathcal P_n}|\bra{H_n(\phi)}P\ket{H_n(\phi)}|^4\). The sum due to \(\{I,X\}\) strings will be \(\frac{2\left(\cos \phi - 1\right)}{2^n} + 1\). Conversely, for \(\{I, Z\}\) strings the sum will evaluate to \(\frac{2\left(\cos \phi - 1\right)}{2^n} + |\beta|^2 =0\). For strings that include the Pauli-\(Y\), the summation comes from \(\textrm{sum}_{23}\) as in equation \eqref{eq: sum for pauli 23}. More generally, for every even integer Rényi index \(\alpha\geq2\), the following holds:

\begin{align}
\label{eq: M_2 Magic for CZ gates}
M_\alpha(\ket{H_n(\phi)}) &= \frac{1}{1-\alpha}\log_2 \left(2^{-n}\sum_{P\in\mathcal P_n} |\bra{H_n(\phi)}P\ket{H_n(\phi)}|^{2\alpha}\right) \nonumber\\
&= \frac{1}{1-\alpha}\log_2
\left(
2^{-n} + (1 - 2^{-n}) \left(\frac{2 \cos \phi -2}{2^n} + 1\right)^{2\alpha} + 
\frac{\left(2^n - 2\right) \left(1 - 2^{-n}\right)}{2} \left(\frac{2\cos\phi - 2}{2^n}\right)^{2\alpha} \right. \\ \nonumber
& \quad \quad \quad \quad \quad \quad \;+ \left.
\frac{\left(2^n - 1\right) }{2} \left(\frac{2\sin\phi}{2^n}\right)^{2\alpha}
\right).
\end{align}

\subsection{\(CZ_e\)-formed Unitary Magic Equivalence to Weighted Hypergraph States (Lemma~\ref{lem:choi-hypergraph-duality})}
\label{app : CZ_e^n gate equivalence}

In this section we provide the constructive proof of
Lemma~\ref{lem:choi-hypergraph-duality}. Given a weighted hypergraph
$H=(V,E)$ on $n$ vertices with phase map
$\boldsymbol\phi=(\phi_e)_{e\in E}$, recall that
\begin{equation}
    U_H(\boldsymbol\phi)=\prod_{e\in E}CZ_e(\phi_e), \quad
    \ket{H(\boldsymbol\phi)}=U_H(\boldsymbol\phi)\ket{+}^{\otimes n}.
\end{equation}
Let \(A\) and \(S\) denote the ancilla and system registers, respectively. The normalized Choi state of the unitary channel generated by $U_H(\boldsymbol\phi)$ is
\begin{equation}
    |U_H(\boldsymbol\phi)\rangle\rangle
    =\left(I_A^{\otimes n}\otimes U_H(\boldsymbol\phi)\right)
       \ket{\Phi^+}_{AS}^{\otimes n}
    =\frac{1}{\sqrt{2^n}}\sum_{i=0}^{2^n-1}
       \ket{i}_A\otimes U_H(\boldsymbol\phi)\ket{i}_S.
\end{equation}

Apply Hadamard gates to the ancilla register. Writing \(i_v\) and \(j_v\)
for the bits associated with the system and ancilla qubits labeled by
\(v\in V\), respectively, gives
\begin{align}
&\left(H_A^{\otimes n}\otimes I_S^{\otimes n}\right)
 |U_H(\boldsymbol\phi)\rangle\rangle \nonumber\\
&\quad=\frac{1}{2^n}\sum_{i,j=0}^{2^n-1}
 (-1)^{\sum_{v=1}^n i_vj_v}
 e^{i\sum_{e\in E}\phi_e\prod_{v\in e}i_v}
 \ket{j}_A\otimes\ket{i}_S \nonumber\\
&\quad=\left(\prod_{v=1}^n CZ_{A_v,S_v}\right)
 \left(\prod_{e\in E}CZ_{\{S_v:v\in e\}}(\phi_e)\right)
 \ket{+}_A^{\otimes n}\otimes\ket{+}_S^{\otimes n}.
\label{eq: choi state hypergraph equivalence}
\end{align}
The first product contains only two-qubit controlled-\(Z\) gates and is
therefore a Clifford unitary, although it is not local. Applying that same
product once more removes the cross-register edges. Thus, with
\begin{equation}
 C_H=\left(\prod_{v=1}^n CZ_{A_v,S_v}\right)
     \left(H_A^{\otimes n}\otimes I_S^{\otimes n}\right),
\end{equation}
we obtain
\begin{equation}
 C_H|U_H(\boldsymbol\phi)\rangle\rangle
 =\ket{+}_A^{\otimes n}\otimes
   \left(\prod_{e\in E}CZ_{\{S_v:v\in e\}}(\phi_e)\right)
   \ket{+}_S^{\otimes n}
 =\ket{+}_A^{\otimes n}\otimes\ket{H(\boldsymbol\phi)}_S.
\end{equation}
Finally, the SRE is invariant under Clifford unitaries and additive
\cite{Leone/Stabilizer_Renyi_entropy/2022}. Consequently,
\begin{equation}
M_\alpha\left(|U_H(\boldsymbol\phi)\rangle\rangle\right)
 =M_\alpha\left(
   \ket{+}^{\otimes n}\otimes\ket{H(\boldsymbol\phi)}
  \right)
 =M_\alpha\left(\ket{H(\boldsymbol\phi)}\right).
\end{equation}
The previous argument applies to an arbitrary weighted-hypergraph unitary. In the common-phase single-edge case \(E=\{e\}\), with \(|e|=n\), it gives the equivalence between the magic of \(CZ_e(\phi)\) and that of the complete \(n\)-qubit, \(n\)-uniform weighted hypergraph state.

\section{Further details about the applications}

\subsection{Quantum Fourier Transform as a Weighted Complete Bipartite Graph (Proposition~\ref{Prop:QFT_Weighted_duality})}

The Quantum Fourier Transform (QFT) \cite{Nielsen/Quantum_computation_information/2010} is an essential primitive of many quantum algorithms such as Shor's Factoring Algorithm \cite{Shanks/walsh_haddamard_transform/1969} or quantum phase estimation (QPE) \cite{QPE/Kitaev/1995}. Analogous to the classical discrete Fourier transform, it converts a signal from the time domain to frequency one, and its unitary action over an $n$-qubit register is given by 
%
\begin{equation}
\label{eq:qft-action}
    \mathrm{QFT}_n\ket{j}
    =\frac{1}{\sqrt{2^n}}\sum_{k=0}^{2^n-1}
      e^{2\pi i j k/2^n}\ket{k}.
\end{equation}
To analyze the non-stabilizer properties of the QFT unitary, as discussed in the main part of the letter, we use its normalized Choi vector. Concretely, let \(A\) and \(S\) denote the ancilla and system registers. Then
\begin{align}
    |\mathrm{QFT}_n\rangle\rangle
    &=\frac{1}{\sqrt{2^n}}\sum_{j=0}^{2^n-1}
      \ket{j}_A\otimes\mathrm{QFT}_n\ket{j}_S \nonumber\\
    &=\frac{1}{2^n}\sum_{j,k=0}^{2^n-1}
      e^{2\pi i j k/2^n}\ket{j}_A\otimes\ket{k}_S.
    \label{eq:qft-choi-vector}
\end{align}
By writing \(j=\sum_{v=1}^n2^{n-v}j_v\) and
\(k=\sum_{z=1}^n2^{n-z}k_z\). Then, $\frac{2\pi jk}{2^n}=2\pi\sum_{v,z=1}^n2^{n-v-z}j_vk_z,$ and \eqref{eq:qft-choi-vector} reads
\begin{equation}
    |\mathrm{QFT}_n\rangle\rangle
    =\prod_{v=1}^{n}\prod_{z=1}^{n}
      CZ_{A_v,S_z}\!\left(2\pi\,2^{n-v-z}\right)
      \ket{+}_A^{\otimes n}\ket{+}_S^{\otimes n}.
    \label{eq:qft-choi-weighted-graph}
\end{equation}
This is a complete bipartite weighted graph with the edge-dependent phase map \(\phi_{v,z}=2\pi2^{n-v-z}\). Edges with \(v+z\le n\) have phases that
are integer multiples of \(2\pi\) and therefore act as the identity. The edges with \(v+z=n+1\) have phase \(\pi\) and are ordinary two-qubit
\(CZ\) gates. Applying those same gates again is a Clifford transformation that removes the complete \(CZ\) diagonal. After this transformation,
\(A_1\) and \(S_1\) are isolated in \(\ket{+}\) states.

By setting \(n'=n-1\) and relabeling the remaining vertices \(v'=v-1 \;\; \& \;\;z'=z-1\) the nonstabilizer part of the Choi vector is
\begin{equation}
    \ket{\widetilde{\mathrm{QFT}}_{n'}}
    =\prod_{v'=1}^{n'}\prod_{z'=n'-v'+1}^{n'}
      CZ_{A_{v'},S_{z'}}\!\left(
        2\pi\,2^{n'-v'-z'-1}
      \right)
      \ket{+}^{\otimes2n'}.
    \label{eq:qft-reduced-weighted-graph}
\end{equation}
Consequently, $M_\alpha\left(|\mathrm{QFT}_n\rangle\rangle\right)=M_\alpha\left(\ket{\widetilde{\mathrm{QFT}}_{n'}}\right)$, as the two states differ only by a Clifford operation.

\subsection{Stabilizer Work for complete hypergraph states (Lemma \ref{lemm:Stab_fidelity_complete_uniform})}

\begin{Proposition}[Stabilizer work of a single weighted hyperedge]
\label{prop:stabilizer-work-single-edge}
For \(n\geq2\), set \(d_n=2^n\). The stabilizer work of
\(\ket{H_n(\phi)}\), for \(\beta>0\), is
\begin{equation}
\label{eq:stabilizer_work_complete_hypergraph}
    \mathcal{W}_{\beta}\!\left(H_n(\phi)\right)
    =\log_{2}\!\left[
      \frac{d_n\bigl(\cosh\beta-1\bigr)}
           {D_{n,\phi}(\beta)}
    \right],
\end{equation}
where
\begin{align}
D_{n,\phi}(\beta)
={}&\cosh\beta-1 \nonumber+(d_n-1)\left[\cosh\!\left(\beta\left[1+
    \frac{2(\cos\phi-1)}{d_n}\right]\right)-1\right] \nonumber\\
&+\frac{d_n(d_n-1)}{2}\left[\cosh\!\left(
    \frac{2\beta\sin\phi}{d_n}\right)-1\right] +\frac{(d_n-1)(d_n-2)}{2}\left[\cosh\!\left(
    \frac{2\beta(\cos\phi-1)}{d_n}\right)-1\right].
\end{align}

For fixed \(\beta>0\) and \(\phi\), set \(q_\phi=1-\cos\phi\). As \(d_n\to\infty\),
\begin{align}
D_{n,\phi}(\beta)
={}&d_n(\cosh\beta-1)
 +2\beta q_\phi(\beta-\sinh\beta)\nonumber\\
&+\frac{2\beta q_\phi(\sinh\beta-\beta)
 +2\beta^2q_\phi^2(\cosh\beta-1)}{d_n}
 +\mathcal O(d_n^{-2}).
\end{align}
In particular, \(D_{n,\phi}(\beta)/d_n=\cosh\beta-1+2\beta q_\phi(\beta-\sinh\beta)/d_n+\mathcal O(d_n^{-2})\).
\end{Proposition}

\begin{proof}
For \(n\geq3\), the Pauli-class expectations for the single-edge state
follow from Theorem~\ref{thm:complete-uniform-sre}; the same counts for \(n=2\) follow directly from the Dicke-basis formula \eqref{eq:dicke-pauli-class-expectation}. Besides the identity expectation \(1\), the \(d_n-1\) nonidentity \(I/X\) strings have expectation \(1+2(\cos\phi-1)/d_n\). The \(d_n(d_n-1)/2\) strings with odd \(Y\) parity have expectation of magnitude \(2|\sin\phi|/d_n\), and the remaining \((d_n-1)(d_n-2)/2\) contributing strings have magnitude
\(2|\cos\phi-1|/d_n\). All other expectations vanish. Summing \(\cosh(\beta\langle P\rangle)-1\) over all these contributions gives
the stated result.
\end{proof}

\begin{figure*}[t]
    \centering
    \includegraphics[width=0.92\textwidth]{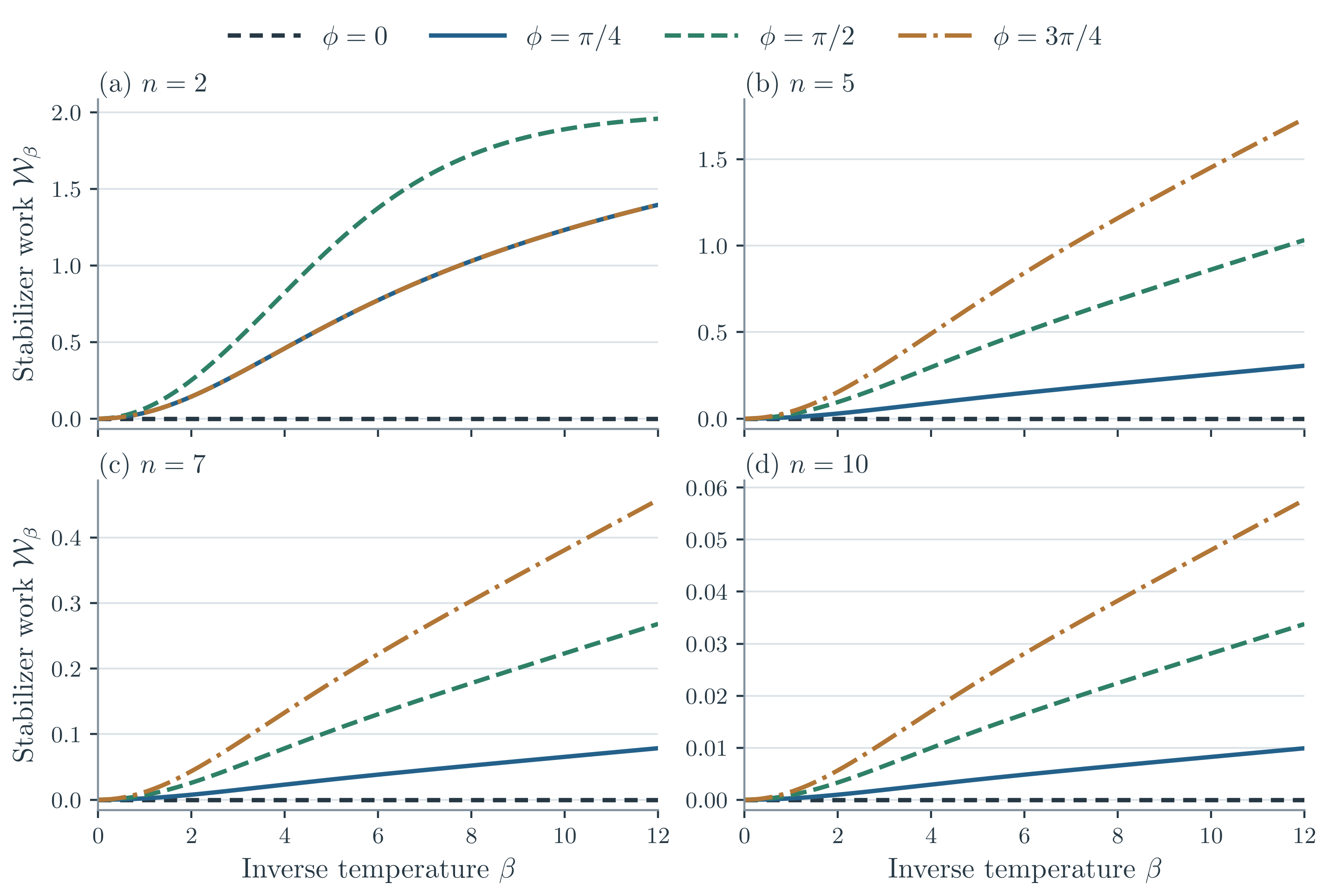}
    \caption{Stabilizer work \(\mathcal{W}_{\beta}(H_n(\phi))\) from
    Eq.~\eqref{eq:stabilizer_work_complete_hypergraph} as a function of
    inverse temperature \(\beta\) for \(n\in\{2,5,7,10\}\) and
    \(\phi\in\{0,\pi/4,\pi/2,3\pi/4\}\).}
    \label{fig:stabilizer-work-single-edge}
\end{figure*}

Fig.~\ref{fig:stabilizer-work-single-edge} shows the resulting
dependence on inverse temperature and phase for different qubit
sizes. The stabilizer work vanishes at \(\phi=0\), where the state is a stabilizer
state, and decreases in magnitude as the single hyperedge grows.

\section{Further Numerical Results}

We present additional \(M_2\) results for hypergraph families beyond the complete permutation-invariant case studied in the main text.

\subsection{\label{sec:level 2} General Weighted Hypergraphs}

As noted in the main text, direct evaluation of the SRE for a general \(n\)-qubit weighted hypergraph state requires evaluating \(4^n\) Pauli expectations. Here we report \(M_2\) for several hypergraph families, many of which are not permutation invariant:

\begin{enumerate}
    \item Weighted linear-cluster states for \(n\in\{1,\ldots,9\}\).
    \item Four- and nine-qubit weighted square-lattice cluster states.
    \item Representatives of four-qubit hypergraphs at \(\phi=\pi\).
    \item Random \(k\)-uniform hypergraphs.
\end{enumerate}

\subsubsection{Weighted cluster states}

\begin{figure*}[htbp]
    \centering
    \includegraphics[width=0.32\linewidth]{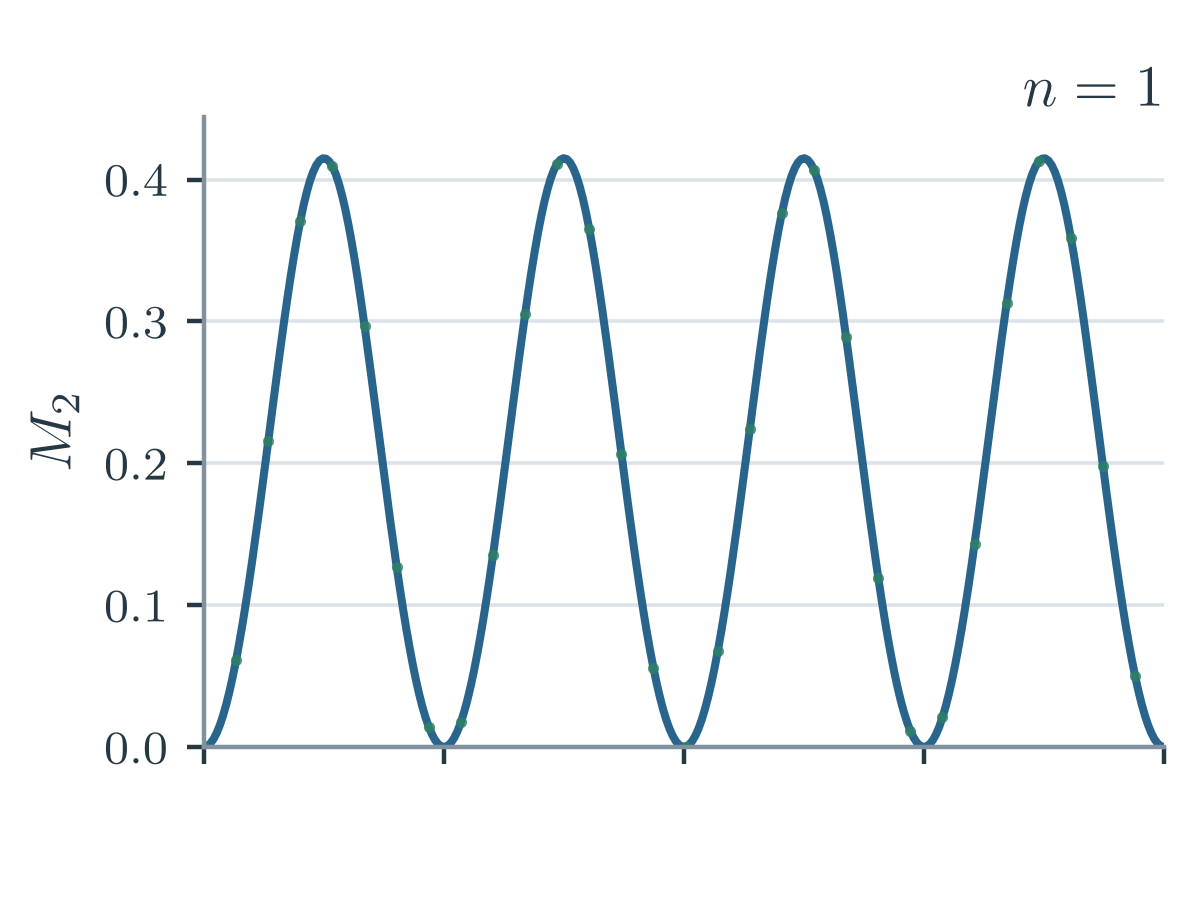}\hfill\includegraphics[width=0.32\linewidth]{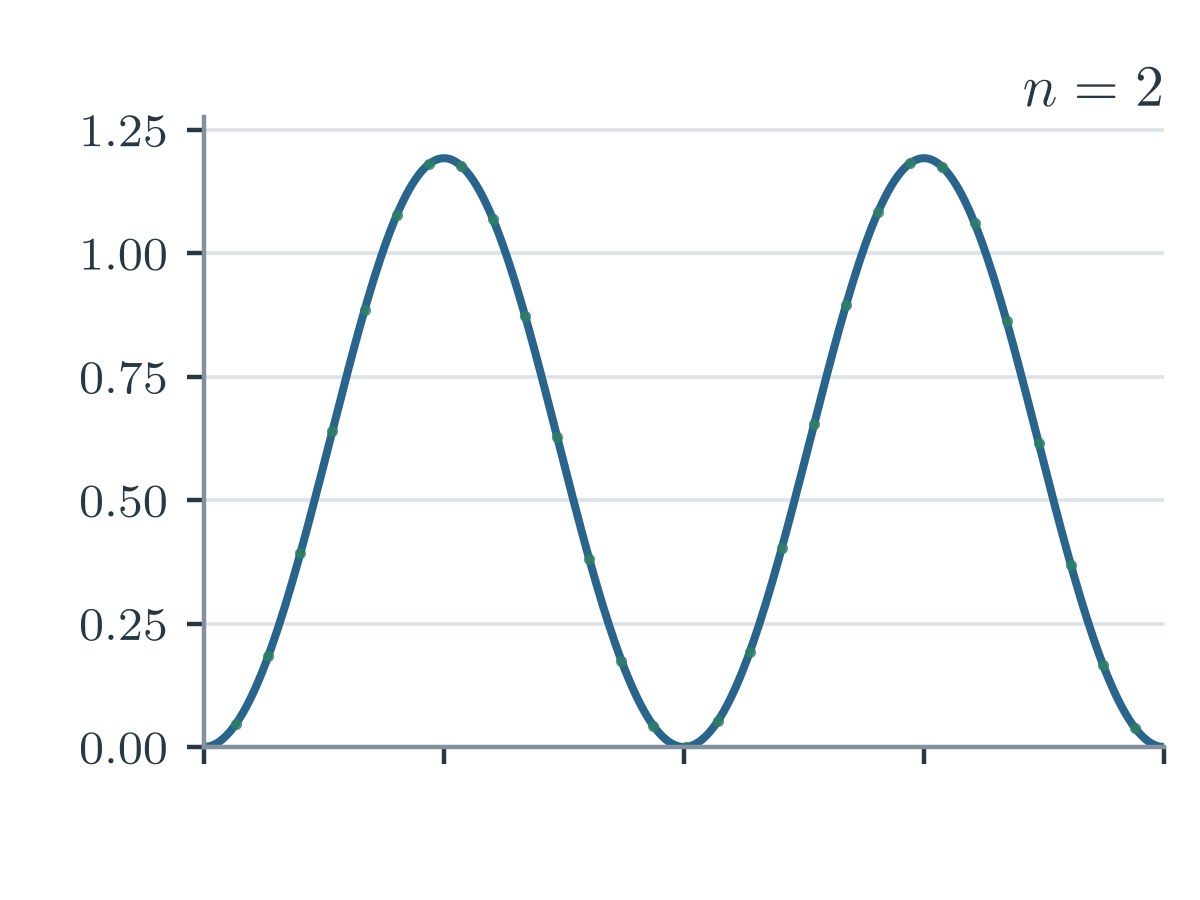}\hfill\includegraphics[width=0.32\linewidth]{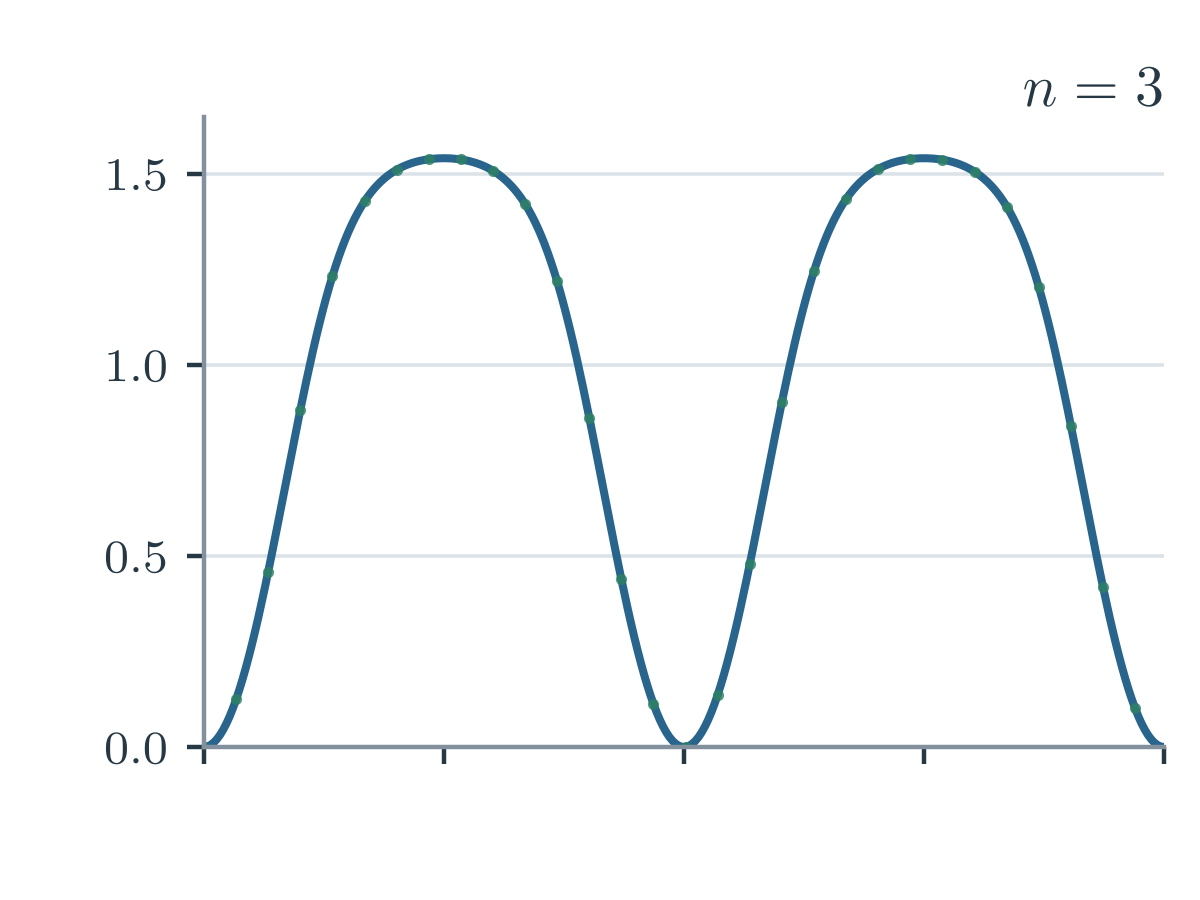}\\
    \includegraphics[width=0.32\linewidth]{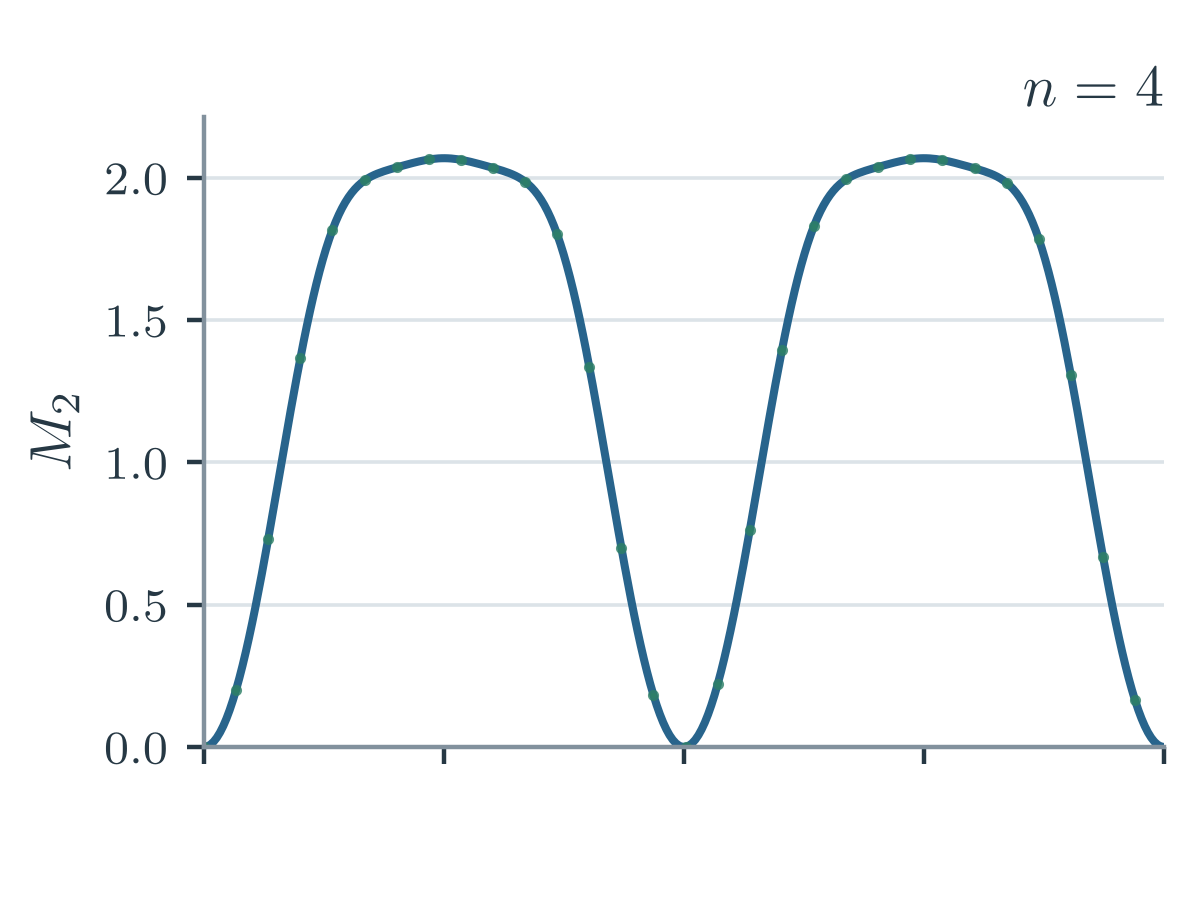}\hfill\includegraphics[width=0.32\linewidth]{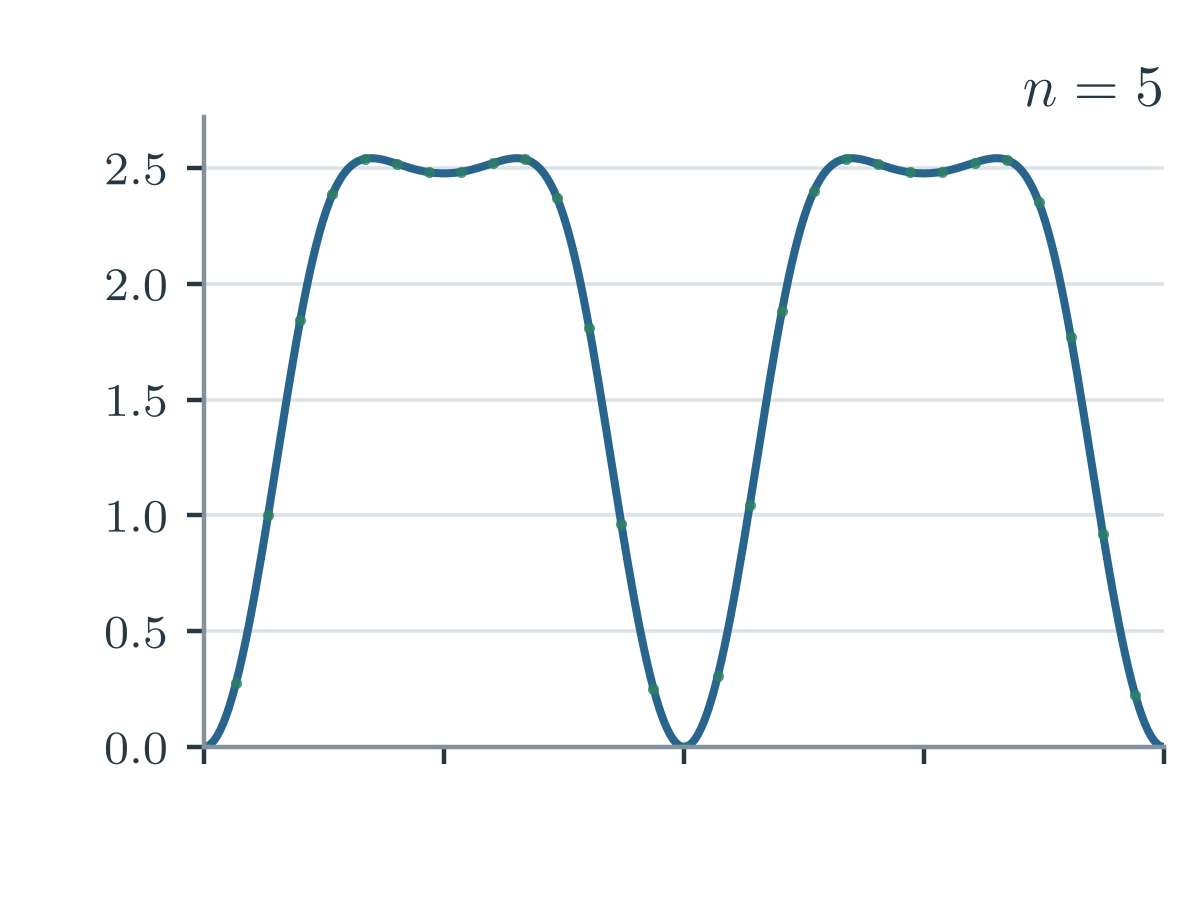}\hfill\includegraphics[width=0.32\linewidth]{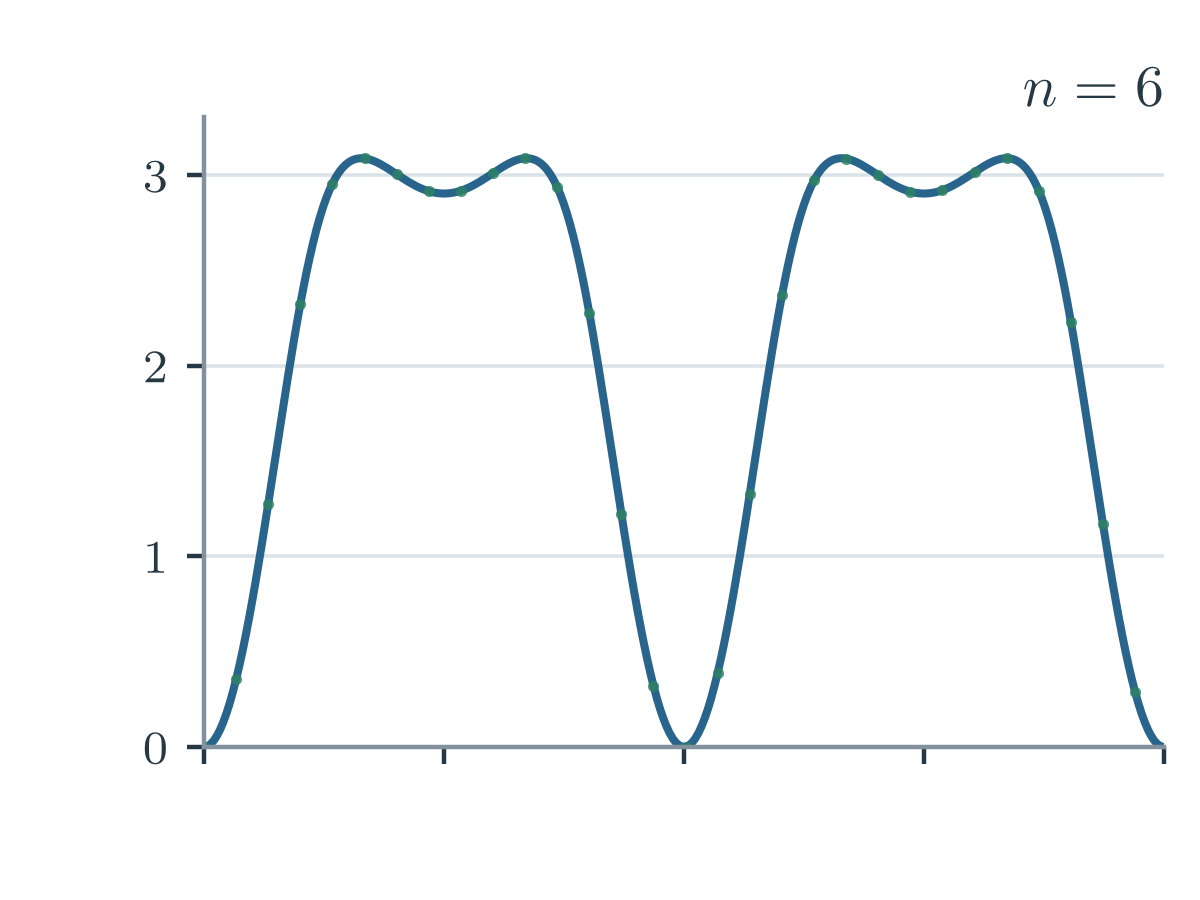}\\
    \includegraphics[width=0.32\linewidth]{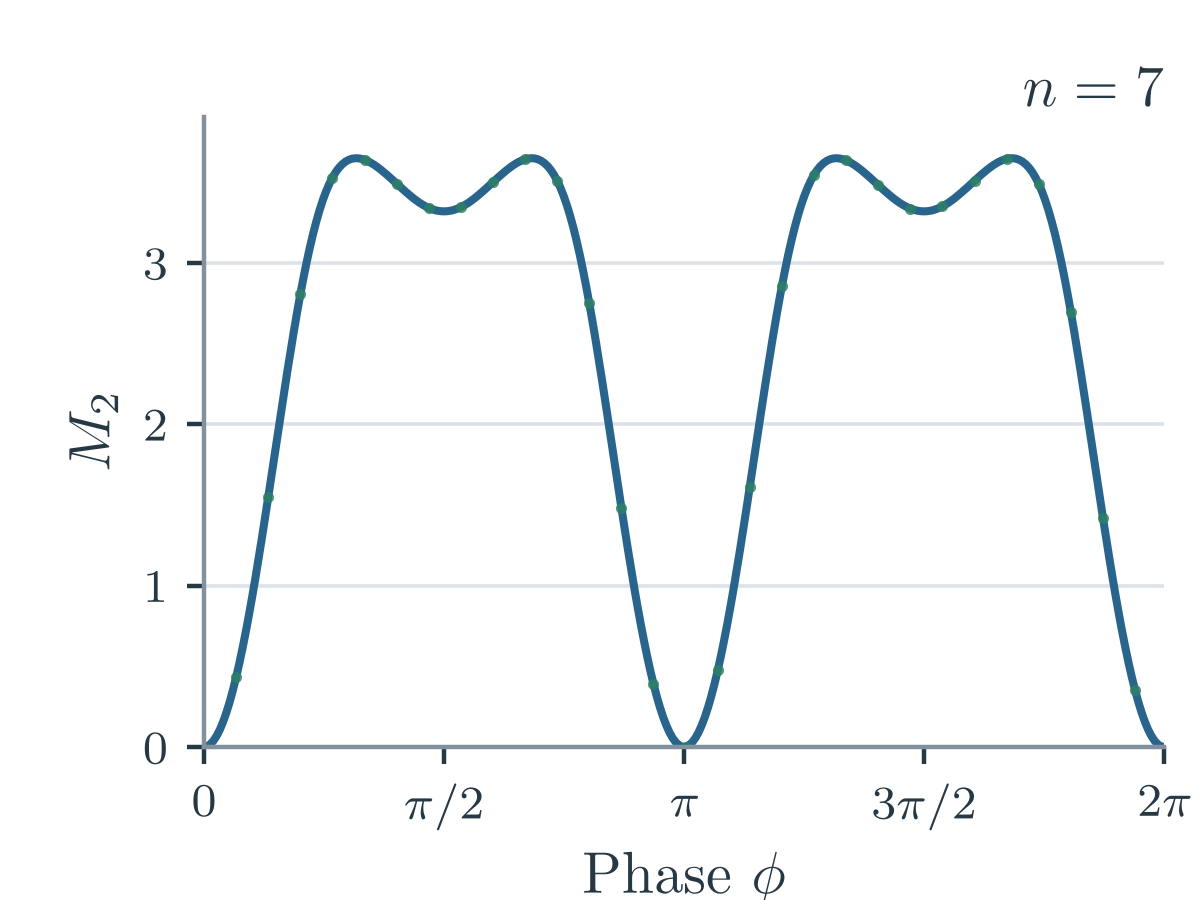}\hfill\includegraphics[width=0.32\linewidth]{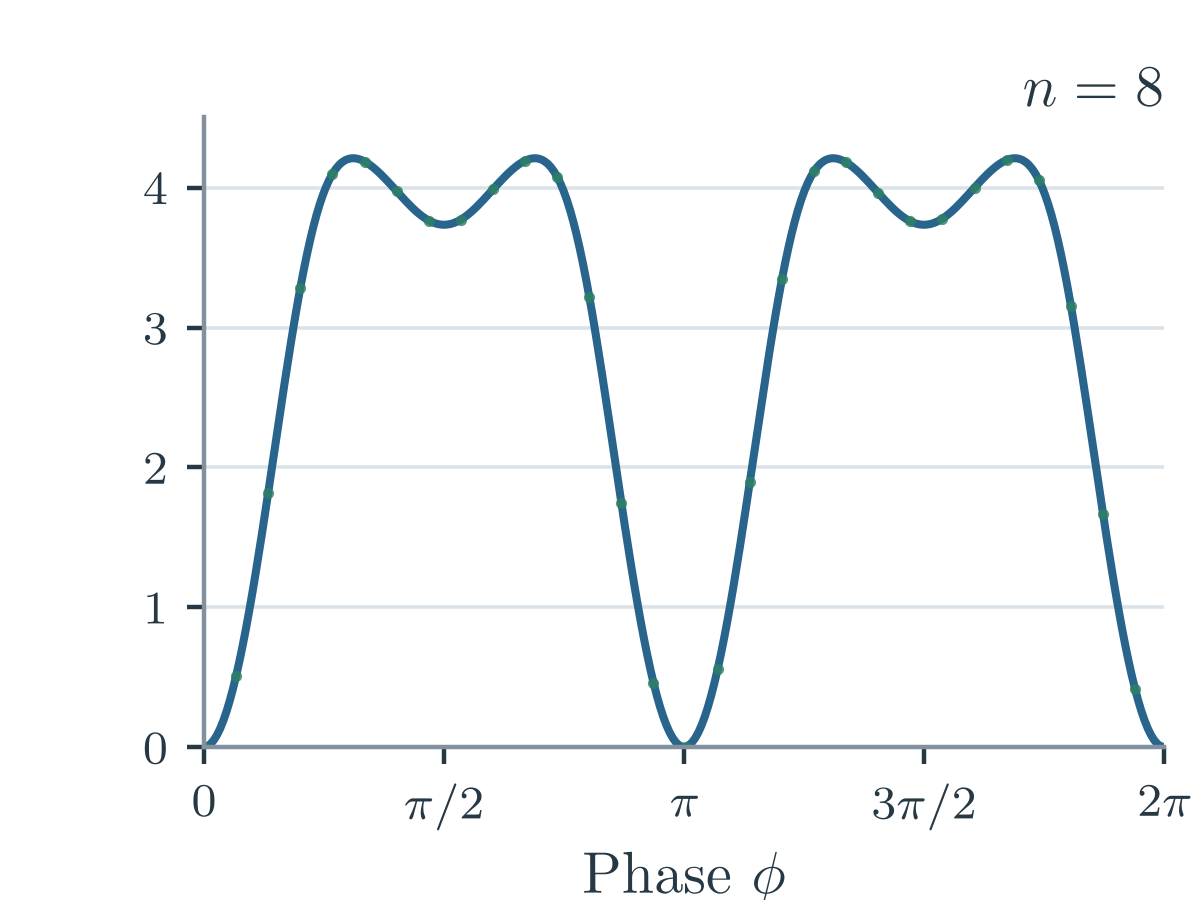}\hfill\includegraphics[width=0.32\linewidth]{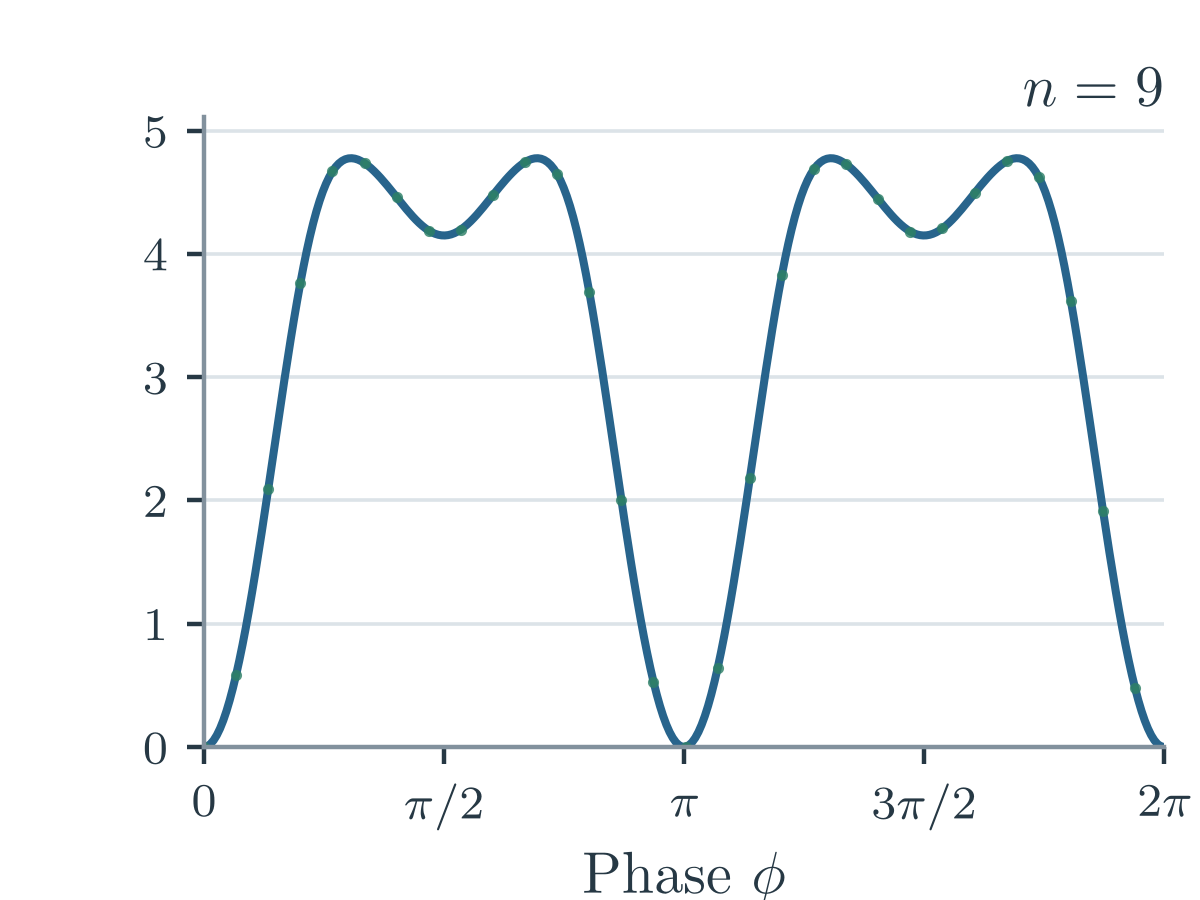}\\
    
    \caption{Second SRE, \(M_2\), versus the common phase \(\phi\) for weighted linear-cluster states with \(n\in\{1,\ldots,9\}\), shown in row-major order. Each profile vanishes at \(\phi\in\pi\mathbb Z\), where the phase gates are Clifford and the states are stabilizer states.}
    \label{fig: 1-9 linear cluster state figures}
\end{figure*}

The SRE results for weighted linear-cluster states with \(n\in\{1,\ldots,9\}\) are shown in Fig.~\ref{fig: 1-9 linear cluster state figures}. For \(n=1\), the curve is the SRE of the phase gate \(Z(\phi)=\mathrm{diag}(1,e^{i\phi})\), evaluated through its normalized Choi state \(|Z(\phi)\rangle\rangle=(\mathbb I\otimes Z(\phi))(\ket{00}+\ket{11})/\sqrt{2}\). Its plotted maximum is approximately \(M_2=0.415\) at \(\phi=\pi/4\), where \(Z(\pi/4)=T\). For every profile, \(M_2\) vanishes at \(\phi=l\pi\) with \(l\in\mathbb Z\), as the phase gates are then Clifford and the states are stabilizer states.

\begin{table}[hb]
\caption{\label{tab:table1 real}%
Maximum SRE Data \(M_2\) for 1-9 qubit linear cluster states
}
\begin{ruledtabular}
\begin{tabular}{lccc}
\textrm{Qubit Count}&
\textrm{Edge Cardinality}&
\textrm{Max Magic\footnote{Magic is quantified at \(\alpha = 2\)}} &
\textrm{Max Magic Ratio\footnote{Max Magic over Number of Qubits}}\\
\colrule
1& 1& 0.4150 &0.4150 \\
2& 2&1.1926 &0.5963 \\
3& 2&1.5406& 0.5135 \\ 
4& 2&2.0692 &0.5173 \\
5& 2&2.5420&0.5084 \\ 
6& 2&3.0899&0.5150 \\
7& 2&3.6481&0.5212 \\
8& 2&4.2112&0.5264 \\
9& 2&4.7771&0.5308 \\
\end{tabular}
\end{ruledtabular}
\end{table}
The weighted linear-cluster families with \(2\leq n\leq9\) have a local maximum at \(\phi=\pi/2\), where each edge gate is the controlled-\(S\) gate \(CS = \begin{psmallmatrix}
    I & 0 \\
    0 & S
\end{psmallmatrix}\). As the qubit count increases, the peak separates into two and begins to move away from \(\pi/2\). The maximum magic value for each qubit count is recorded in Table~\ref{tab:table1 real}.

\subsubsection{Weighted Square-lattice Cluster States }

\begin{figure*}[htbp]
    \centering
    \includegraphics[width = 0.48\linewidth]{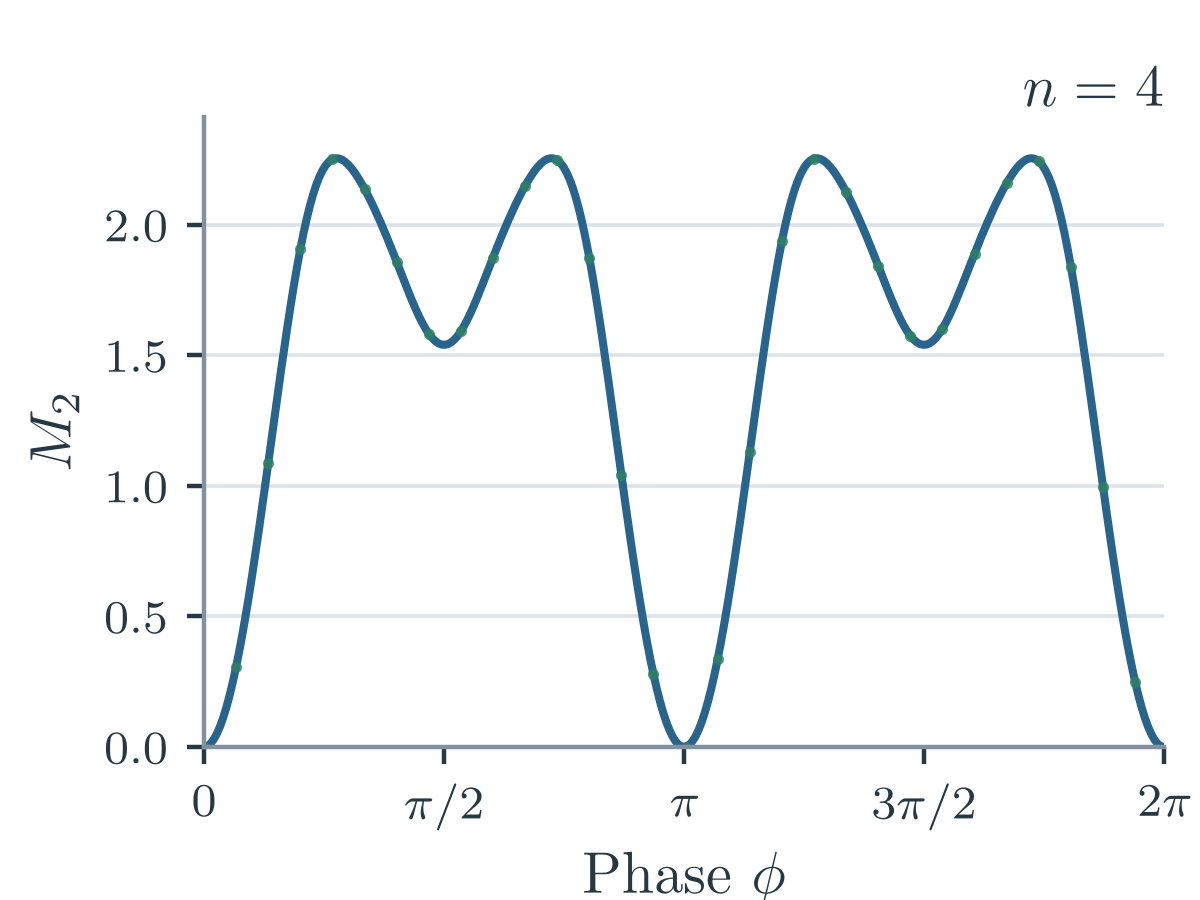}\hspace{0.02\linewidth}\includegraphics[width =0.48\linewidth]{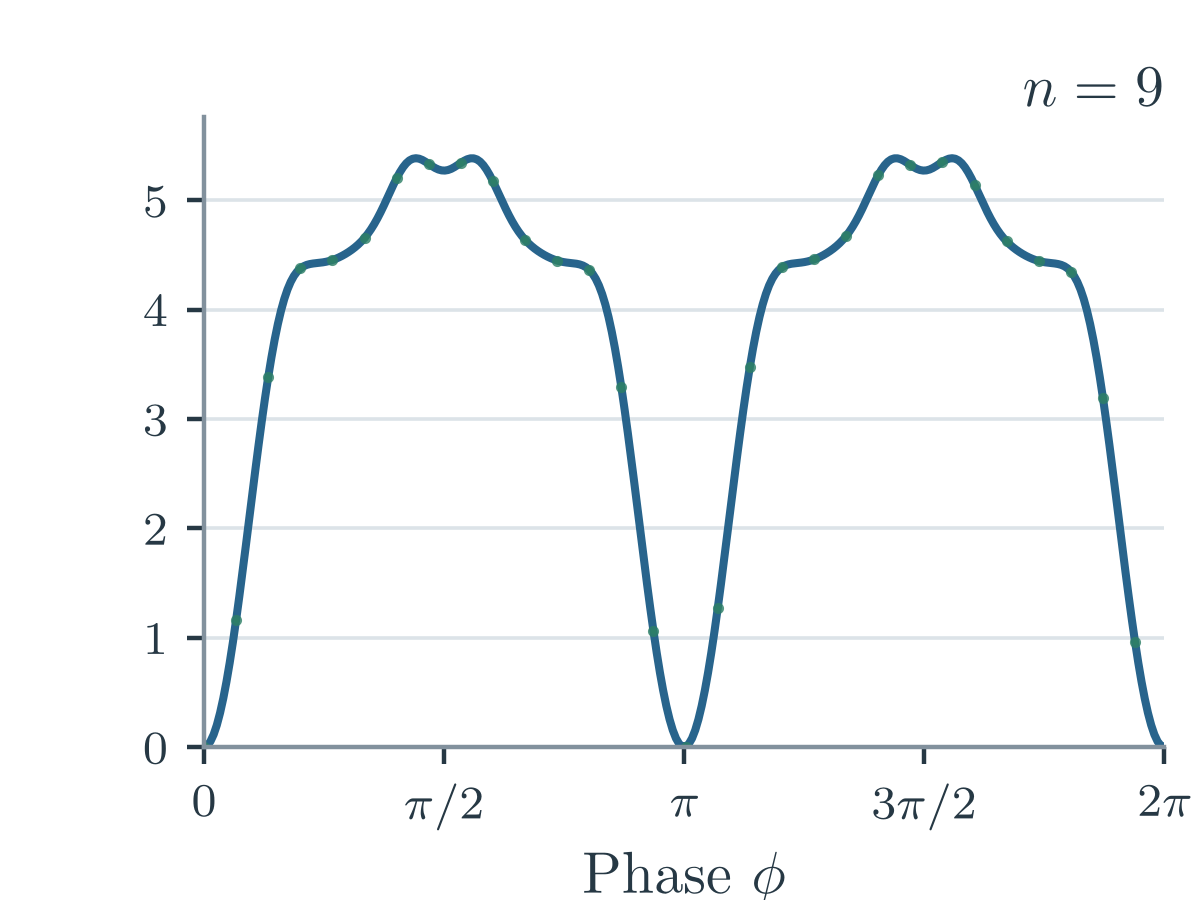}\\[5pt]
    
    \caption{Plot of $\alpha=2$ SRE against the phase angle \(\phi\) for 4- and 9-qubit square lattice states. For \(\phi = m\pi\), the SRE vanishes as for these phases the state is just  an unweighted graph (stabilizer) state.}
    \label{fig: 4 and 9 qubit square lattice states}
\end{figure*}

Two-dimensional square-lattice cluster states are a standard resource for MBQC, where measurements in suitable bases implement quantum operations \cite{Nielsen/Cluster_state_computation/2006}. We evaluate the SRE \(M_2\) of four- and nine-qubit square lattices with a common edge phase \(\phi\), as shown in Fig.~\ref{fig: 4 and 9 qubit square lattice states}.

As for the linear cluster states, \(M_2\) vanishes at \(\phi\in\mathbb{Z}\pi\), when the edge gates prepare stabilizer graph states. Both square-lattice curves exhibit a local minimum at \(\phi=\pi/2\). Table~\ref{tab:table2 4-9 qubit square lattice data} gives their peak SRE and peak SRE per qubit. At each qubit count considered, the square lattice has a higher peak SRE per qubit than the corresponding linear cluster state in Table~\ref{tab:table1 real}.

\begin{table}[htbp]
\caption{\label{tab:table2 4-9 qubit square lattice data}Maximum \(M_2\) data for four- and nine-qubit weighted square-lattice states.}
\begin{ruledtabular}
\begin{tabular}{lcc}
\textrm{Qubit Count}&
\textrm{Max Magic} &
\textrm{Max Magic Ratio}\\
\colrule
4& 2.2556 &  0.5639 \\
9& 5.3853 & 0.5984 \\

\end{tabular}
\end{ruledtabular}
\end{table}

\subsubsection{Four-qubit hypergraph representatives at \(\phi=\pi\)}

For a fixed set of $n$ labeled vertices, there are \(2^n-1\) nonempty possible hyperedges and hence \(2^{2^n-1}\) hypergraphs. This count of edge sets does not imply as many distinct entanglement classes or magic values.

At \(\phi=\pi\), the controlled-phase gates are unweighted. Local Pauli operations and vertex permutations map hypergraph states to other hypergraph states while preserving \(M_2\), since both are Clifford transformations. For four qubits, Ref.~\cite{Guhne/Hypergraph_state_entanglement/2014} groups hypergraphs under these operations and then uses entanglement invariants to distinguish 27 representatives inequivalent under general local unitaries (LU). Fig.~3 of that reference displays the numbered representatives alongside the GHZ and cluster graph states, which are also included in our data.

Table~\ref{tab:table3 4 qubit lu equivalence} summarizes the SRE of these representatives. Although the numbered representatives are LU-inequivalent, classes \(1\)--\(16\), whose largest hyperedges have cardinality three, share one nonzero \(M_2\) value. Classes \(17\)--\(27\), which contain a four-vertex hyperedge, share the other. In the latter group, local Pauli operations can remove the three-vertex hyperedges without changing \(M_2\), as reflected in Fig.~3 of Ref.~\cite{Guhne/Hypergraph_state_entanglement/2014}. The GHZ and cluster graph states have zero magic up to numerical precision. Sharing an SRE value does not imply LU equivalence: \(M_2\) is invariant under Clifford transformations, including local Paulis and two-qubit \(CZ\) gates, but not under arbitrary local unitaries.

An exhaustive enumeration of four-qubit hypergraphs with hyperedges of cardinality two through four further shows that, at \(\phi=\pi\), adding a distinct hyperedge of a cardinality already present leaves \(M_2\) unchanged in this family. This pattern need not hold for other system sizes or phases. Away from \(\phi=\pi\), local Pauli operations generally change hyperedge phases, so the transformed state need not remain in the uniformly weighted family.

\begin{table}[htbp]
\caption{\label{tab:table3 4 qubit lu equivalence}%
Stabilizer R\'enyi entropy \(M_2\) at \(\phi=\pi\) for 4-qubit hypergraph representatives
}
\begin{ruledtabular}
\begin{tabular}{lcc}
\textrm{Class}&
\textrm{Exact \(M_2\)} &
\textrm{Numerical \(M_2\)} \\

\colrule
1 - 16 & \(\log_2(32/11)\) & 1.5406 \\
17 - 27& \(\log_2(512/197)\) & 1.3779 \\
GHZ \& cluster & \(0\) & \(\sim 0\)\\

\end{tabular}
\end{ruledtabular}
\end{table}

\subsubsection{Random \(k\)-uniform hypergraphs}

\begin{figure*}[t]
    \centering
    \includegraphics[width=0.96\textwidth]{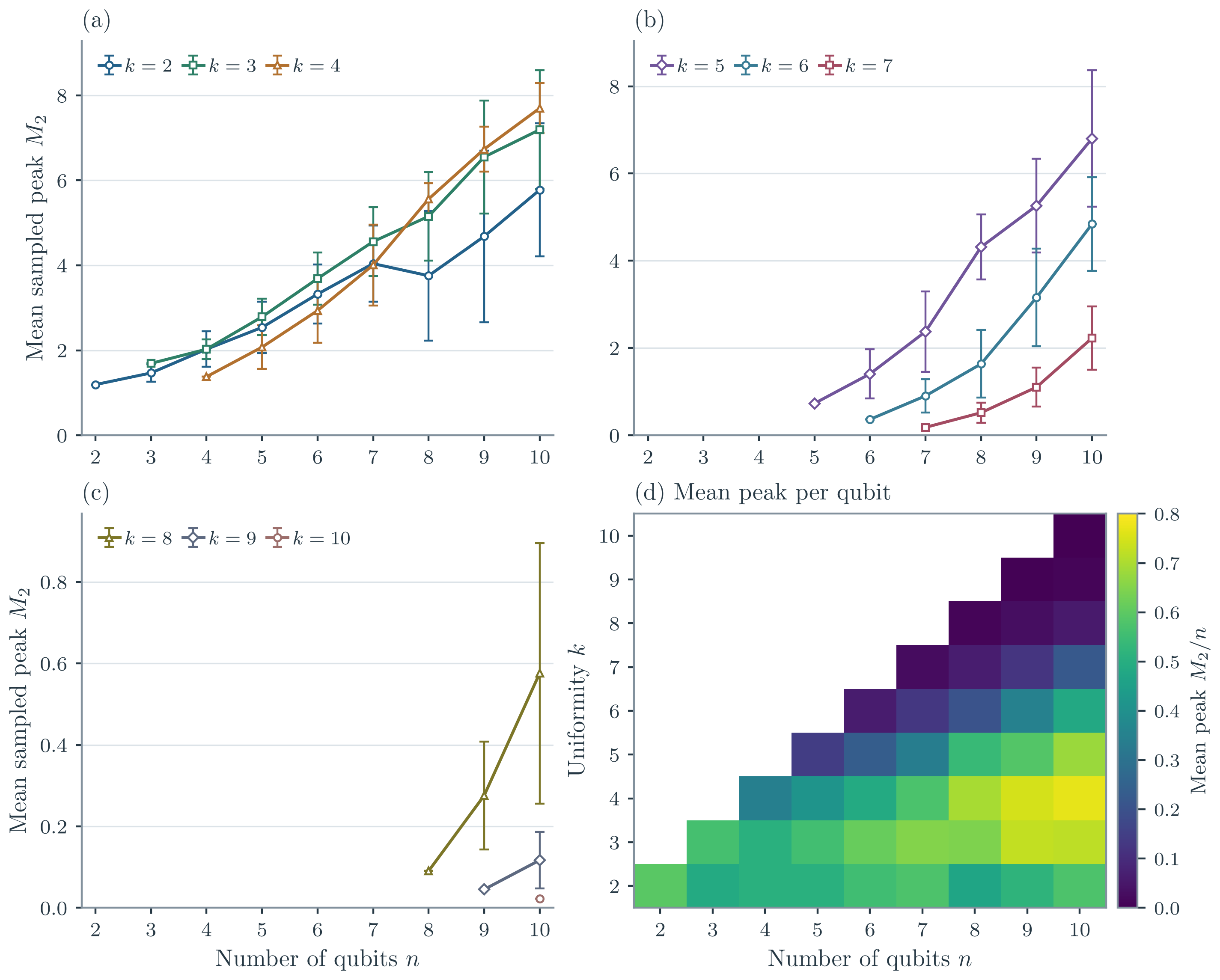}
    \caption{Random \(k\)-uniform weighted hypergraphs. Panels (a)--(c) show the mean sampled peak \(M_2\) against qubit count for \(k=2,3,4\), \(k=5,6,7\), and \(k=8,9,10\), respectively. Each realization is maximized over the same 250-point phase grid. Error bars indicate one population standard deviation of the per-realization peaks, describing variation across sampled edge sets rather than uncertainty in the mean. Panel (d) shows the mean sampled peak divided by \(n\); white cells have \(k>n\) and contain no data. At \(k=n\), only one nonempty edge set exists and its standard deviation vanishes.}
    \label{fig:random-uniform-summary}
\end{figure*}

To examine magic beyond complete uniform hypergraphs, we consider randomly sampled \(k\)-uniform edge sets (Definition~\ref{def:k-uniform-hypergraph}) for \(2\leq k\leq n\leq10\). For each pair \((n,k)\), the sampling routine first selects a nonzero edge count uniformly from \(1,\ldots,\binom{n}{k}\), then selects that many distinct \(k\)-edges. Connectivity is not imposed. Each realization carries a common phase \(\phi\); its \(M_2\) is maximized over a grid of 250 phases in \([0,2\pi]\), and the resulting peaks are summarized in Fig.~\ref{fig:random-uniform-summary}.

Among the recorded sample means, \(k=3\) is largest at \(n=3\) and \(n=5,6,7\), while \(k=4\) is largest at \(n=8,9,10\). At \(n=4\), the \(k=2\) mean is only marginally above the \(k=3\) mean relative to their standard deviations. These rankings describe the sampled means; the overlapping spread bars do not establish a population-level change in the maximizing uniformity. Fixed-\(k\) means need not increase at every step in \(n\), and the edge-count distribution also changes with \(n\), so these data do not isolate the effect of adding a gate. Unlike the complete \(k\)-uniform families studied above, the sampled edge sets contain variable numbers of hyperedges and need not be permutation invariant.

Panel (d) of Fig.~\ref{fig:random-uniform-summary} shows the mean sampled peak per qubit. The larger values are concentrated near \(k=3,4\), consistent with the sample-mean ordering in panels (a)--(c).

\end{document}